\documentclass[twocolumn]{aastex701}
\usepackage{amsmath}
\usepackage{booktabs}
\usepackage{graphicx}
\hypersetup{hypertexnames=false}
\graphicspath{{figures/}}

\shorttitle{Accretion Feedback in CE evolution}
\shortauthors{Wei et al.}
\begin{document}
\title{The Role of Accretion Feedback in Common Envelope Evolution}
\correspondingauthor{Yong Shao}
\author[0009-0001-4454-8428]{Ze-Lin Wei}
\email{} 
\affiliation{Department of Astronomy, Nanjing University, Nanjing 210023, People's Republic of China}
\affiliation{Key Laboratory of Modern Astronomy and Astrophysics, Nanjing University, Ministry of Education, Nanjing 210023, People's Republic of China}
\author[0000-0003-2506-6906]{Yong Shao}
\email[show]{shaoyong@nju.edu.cn}
\affiliation{Department of Astronomy, Nanjing University, Nanjing 210023, People's Republic of China}
\affiliation{Key Laboratory of Modern Astronomy and Astrophysics, Nanjing University, Ministry of Education, Nanjing 210023, People's Republic of China}
\author[0009-0009-4482-6350]{Yu-Dong Nie}
\email{} 
\affiliation{Department of Astronomy, Nanjing University, Nanjing 210023, People's Republic of China}
\affiliation{Key Laboratory of Modern Astronomy and Astrophysics, Nanjing University, Ministry of Education, Nanjing 210023, People's Republic of China}
\author[0000-0002-0584-8145]{Xiang-Dong Li}
\email{} 
\affiliation{Department of Astronomy, Nanjing University, Nanjing 210023, People's Republic of China}
\affiliation{Key Laboratory of Modern Astronomy and Astrophysics, Nanjing University, Ministry of Education, Nanjing 210023, People's Republic of China}

\begin{abstract}
The common-envelope (CE) phase is a crucial but poorly understood stage in binary evolution, acting as a key formation pathway for close binaries and gravitational-wave sources.
In this paper, we conduct one-dimensional hydrodynamical simulations using MESA to model CE evolution in a binary initially containing a $1.4\,M_{\odot}$ neutron star and a $12\,M_{\odot}$ zero-age main-sequence star.
We model the orbital evolution using a drag-force prescription and prescribe accretion feedback (AF) based on a reference accretion rate inferred from the local flow, with hydrogen and helium recombination included in the equation of state.
AF initially heats and expands the gas surrounding the neutron star, thereby reducing the local density, accretion rate, and hydrodynamic drag.
Our eight-model sequence shows that this coupling can slow the inspiral while reducing the total heat deposited in the envelope. Six years into the simulated CE evolution, the orbital separation in the intermediate-feedback model is nearly five times that in the no-feedback model, although including the transfer of orbital angular momentum to the envelope could change this ratio. Accretion initially raises the cumulative heat input, but by this age the reduction in drag heating exceeds the added accretion heat.
AF thus links accretion heating to subsequent orbital dissipation through its effect on the envelope's structure.
\end{abstract}


\section{Introduction}\label{sec:intro}
The common envelope (CE) phase represents a crucial yet poorly understood stage in binary evolution. This phase occurs when an evolved giant or supergiant engulfs its companion, leading to rapid orbital decay and substantial mass loss from the donor star \citep{Paczynski1976,Ivanova2013,Ivanova2020,Ropke2023,Schneider2025}. The CE process plays a key role in forming numerous astrophysical systems, including cataclysmic variables \citep{Paczynski1976,Schreiber2021}, planetary nebulae \citep[e.g.,][]{Boffin2019,Zou2020,Ondratschek2022}, luminous red novae \citep[e.g.,][]{Ivanova2013,Blagorodnova2017}, Thorne--\.{Z}ytkow objects \citep[e.g.,][]{Hutchinson2024,Everson2024}, X-ray binaries \citep{Podsiadlowski2003,Shao2020}, envelope-stripped supernovae \citep[e.g.,][]{Podsiadlowski1992}, and gravitational-wave sources \citep[e.g.,][]{Tauris2017,Shao2021,Renzo2021,Mandel2022}.

Despite its importance, the underlying physics of CE evolution remains elusive due to the complexity of this multi-physical process, which spans large dynamic ranges in both time and space. From a parameterized standpoint, the classical $\alpha$-formalism \citep{van1976,Webbink1984} offers a simplified energy prescription that has been widely employed in population synthesis studies \citep[e.g.,][]{Hurley2002,He2026}. In such studies and some one-dimensional (1D) simulations \citep[e.g.,][]{Marchant2021,Gallegos2023,Nie2025,Nie2026}, the CE ejection efficiency $\alpha$ is typically treated as a constant. However, as noted by \citet{Ivanova2013}, $\alpha$ likely depends on stellar and binary parameters. While specific constant values can be calibrated to reproduce certain observed populations \citep[e.g.,][]{Zorotovic2010,Scherbak2023}, these tuned values do not directly capture the detailed physics of the CE process.

Beyond the orbital energy, which is always considered, additional energy sources may play a crucial role in envelope ejection during CE evolution. One such mechanism is accretion feedback (AF). In this scenario, a compact companion---such as a neutron star (NS) or black hole---accretes material from the surrounding envelope. If the inflowing gas carries sufficient angular momentum, it can form an accretion disk that may launch jets or outflows. The energy released through these outflows interacts with the envelope, depositing heat and momentum that can assist in unbinding the envelope material \citep{Soker2004}. This so-called jet feedback mechanism can create a negative feedback loop: the injected energy inflates the surrounding gas, reducing the local density and thereby moderating the accretion rate onto the companion \citep[e.g.,][]{Grichener2021}. Several three-dimensional (3D) hydrodynamical simulations have shown that jets launched by a companion embedded in a giant envelope can indeed propagate through the envelope and, under favorable conditions, remove substantial envelope mass and significantly decelerate the orbital inspiral of the companion \citep[e.g.,][]{Shiber2019,Diego2022,Zou2022}. The efficiency of this process depends critically on the accretion efficiency, the companion type, and the local environment$-$with NSs and black holes being more capable of launching powerful jets compared to main-sequence companions.

3D hydrodynamical and magnetohydrodynamical simulations have emerged as essential tools for probing the intricate dynamics of CE evolution \citep[e.g.,][]{Passy2012,Ricker2012,Ohlmann2016,Chamandy2018,Sand2020,Lau2022a,Lau2022b,Moreno2022,Vetter2024,Vetter2025,Lau2025}. Nevertheless, 3D simulations remain computationally expensive and often require simplifying assumptions, such as treating the donor's core as a point mass. Their outcomes can also be sensitive to numerical treatments such as gravitational softening \citep[e.g.,][]{Gagnier2025}. Radiation-hydrodynamic calculations also face numerical difficulties in resolving photospheric cooling before substantial envelope expansion \citep[see, e.g.,][]{Lau2025}. Consequently, 1D modeling continues to be a valuable complementary approach for exploring CE evolution.

Detailed 1D simulations often calculate the inspiral of the companion using drag-force formulas---either semi-analytical or calibrated from 3D simulations---and manually deposit energy (e.g., orbital energy or accretion luminosity) in the vicinity of the companion \citep[e.g.,][]{Fragos2019,Bronner2024}. Accretion heating was included in early 1D calculations by \citet{Taam1978}. More recently, \citet{Fragos2019} adopted Eddington-limited accretion luminosity for a NS inside a donor initially of $12\,M_{\odot}$, while \citet{Grichener2021} studied how accretion-powered heating reduces the surrounding density and hence the accretion rate. In this work, we adopt a similar 1D hydrodynamic methodology to follow the response of the envelope and orbit to different AF efficiencies. We examine the competition between reduced drag and additional accretion heating, and its consequences for orbital decay and envelope unbinding.

The remainder of this paper is structured as follows. Section~\ref{sec:method} describes our simulation setup, CE model, and defines the diagnostics used in this study. Section~\ref{sec:results} presents the evolution of the envelope structure, energy budgets, orbital separation, and instantaneous unbound-envelope fractions across the range of AF efficiencies. Finally, in Section~\ref{sec:discussion}, we discuss the implications of our results and summarize the main conclusions of this study. Appendix~\ref{app:diagnostics} provides numerical details and supplementary diagnostics.

\section{Methods}\label{sec:method}
All simulations were performed using version 12115 of the Modules for Experiments in Stellar Astrophysics (MESA) code \citep{Paxton2011,Paxton2013,Paxton2015,Paxton2018,Paxton2019,Jermyn2023}.

\subsection{System Initialization and Pre-CE Evolution}\label{sec:onset}
Each simulation begins with a binary system consisting of a $12\,M_{\odot}$ zero-age main-sequence (ZAMS) primary and a $1.4\,M_{\odot}$ NS secondary, treated as a point mass. The metallicity of the primary is set to $Z=0.02$, and the initial orbit is circular, with a period of 600 days. The configuration of most other parameters controlling stellar and binary evolution follows the approach described by \citet{Nie2025}. We evolve the radial velocities of the donor's mass shells during the pre-CE phase and retain them at CE onset.

We begin the CE calculation when the donor's Roche-lobe overflow (RLO) rate reaches $0.1\,M_{\odot}\,\mathrm{yr}^{-1}$. At this point, the rapidly increasing mass-transfer rate exceeds the donor's global thermal mass-loss rate of approximately $4.6\times10^{-2}\,M_{\odot}\,\mathrm{yr}^{-1}$. This threshold places the start of the hydrodynamic CE calculation within the accelerating mass-transfer phase, before substantial envelope stripping. The preceding rise in the net donor mass-loss rate from about $0.01$ to $0.1\,M_{\odot}\,\mathrm{yr}^{-1}$ takes only 2.4 yr, during which less than 1\% of the envelope is lost and the stellar radius changes by about 2.5\%. The saved models have nearly identical entropy profiles, and their total envelope binding energies differ by less than 0.1\%, whether or not internal energy is included. At CE onset, the donor has a mass of $11.407\,M_{\odot}$, a helium-core mass of $3.135\,M_{\odot}$, and a radius of $430.17\,R_{\odot}$ (Table~\ref{tab:onset}). All our models begin from this same structure. Appendix~\ref{app:prece} examines the timescales and structural changes near CE onset and their implications for the feedback mechanism.

At CE onset, we reinitialize the orbit and envelope spin using the evolved donor structure. The donor has lost $0.593\,M_{\odot}$, and the NS has gained $2.1\times10^{-5}\,M_{\odot}$ through Eddington-limited accretion. Resetting the separation from $652.42$ to $387.15\,R_{\odot}$ places the NS at 90\% of the donor's radius. We initialize the envelope with uniform rotation at 10\% of the initial orbital angular frequency. We adopt this fraction to represent a slowly rotating, asynchronous envelope because the tidal spin-up during engulfment is unresolved. We assign the NS a circular orbital velocity at this point, although its subsequent motion can include both radial and azimuthal components.
\par
\begin{table}[t]
\centering
\caption{Donor and Binary State at CE Switch\label{tab:onset}}
\footnotesize
\begin{tabular*}{\columnwidth}{@{\extracolsep{\fill}}lr@{}}
\toprule
Parameter & Value \\
\midrule
Donor mass, $M_{\star,0}$ & $11.407\,M_{\odot}$ \\
Helium-core mass, $M_{\rm c,0}$ & $3.135\,M_{\odot}$ \\
Envelope mass, $M_{\rm env,0}$ & $8.272\,M_{\odot}$ \\
Donor radius, $R_{\star,0}$ & $430.17\,R_{\odot}$ \\
Binary separation, $a_0$ & $387.15\,R_{\odot}$ \\
Mass removed before CE & $0.593\,M_{\odot}$ \\
Initial spin-to-orbital frequency ratio & $0.1$ \\
RLO rate at CE switch & $0.1\,M_{\odot}\,\mathrm{yr}^{-1}$\\
\bottomrule
\end{tabular*}
\par\smallskip
\noindent\parbox{\columnwidth}{\footnotesize\textit{Note.} We define the envelope as the material exterior to the helium core, whose boundary is set by a hydrogen-abundance threshold of $10^{-4}$. The stellar masses and the mass coordinate of the inner envelope boundary are held fixed during CE evolution. 
}
\end{table}

\subsection{The CE Model}
\label{sec:transport}
\label{sec:flow}
\label{sec:heating}
\label{sec:orbit}
During the CE phase, we employ an implicit shock-capturing hydrodynamics scheme that uses artificial viscosity \citep{Paxton2015}. We evolve the full donor, including its core, on a spherical Lagrangian mesh and treat radiative energy transport using flux-limited diffusion. At low temperatures, the opacity tables account for molecular absorption and equilibrium grain opacity  \citep{Ferguson2005}. Convection follows the Cox mixing-length prescription with a mixing-length parameter of 1.93 and the Ledoux criterion for instability. We evolve the convective velocity using MESA's time-dependent equation so that convective transport responds to changes in the stellar structure.

We hold the chemical abundances fixed during the CE calculation by setting the burning and mixing terms in the abundance equations to zero. Convective heat transport remains active, while the equation of state (EOS) tracks ionization and recombination as the density and temperature change. The associated ionization energy contributes to the internal energy. Nuclear heating and neutrino cooling remain active in the stellar energy equation.

At the outer boundary, we impose a vanishing compression gradient and determine the surface temperature from the local luminosity and radius using the blackbody relation, following the hydrodynamic treatment of  \citet{Fragos2019}. We assign an exterior optical depth of $10^{-4}$ to the outer grid face. Winds and mass transfer are disabled during CE evolution, and all shells remain on the mesh. The boundary moves with the outermost Lagrangian shell as it expands or contracts, and its radiative flux is included in the stellar energy balance.

The subsequent binary orbital evolution is computed using a drag force experienced by the NS as it moves through the envelope. We calculate the relative velocity from the NS motion and the gas flow, including both the gas's radial motion and rotation. In the supersonic regime, the drag-force magnitude is
\begin{equation}
 F_D=C_D\pi R_{\rm HL}^2\rho u^2,\qquad R_{\rm HL}=\frac{2GM_{\rm NS}}{u^2},
 \label{eq:drag}
\end{equation}
where $\rho$ is the local density and $u$ is the relative speed. We use the drag and accretion coefficients calibrated for stratified flow by  \citet{De2020}, applying the interpolation and NS-accretion correction described by \citet{Holgado2021}. In the subsonic regime, we use the drag prescription of \citet{Ostriker1999} and adopt a Bondi-normalized accretion rate. The supersonic and subsonic prescriptions join smoothly near Mach unity. Appendix~\ref{app:accretion} gives their definitions and ranges of applicability.

Orbital motion includes drag and the gravity of the evolving donor mass enclosed within the orbit. We also include the NS's spherically averaged gravity in the radial stellar equations. The envelope's rotation evolves with its structure and internal angular-momentum transport; tidal synchronization is disabled during CE evolution. We do not deposit the angular momentum removed from the orbit by drag into the envelope.

We account for AF by parameterizing its efficiency and neglect both the mass growth of the NS due to accretion and the consequent additional mass loss from the donor star during the CE phase. The deposited AF power is
\begin{equation}
 L_{\rm AF}=\zeta\frac{GM_{\rm NS}\dot M_{\rm ref}}{R_{\rm NS}},\label{eq:laf}
\end{equation}
where $R_{\rm NS}=10$ km and $\dot M_{\rm ref}$ is the reference accretion rate estimated from the local flow. The efficiency $\zeta$ specifies the fraction of this reference accretion power deposited as heat in the envelope, incorporating the conversion of accretion energy into outflows and their thermal coupling to the surrounding gas. The deposited power comes from the mechanical energy of accretion-driven outflows and may exceed the Eddington luminosity, which characterizes radiative force balance. We explore eight efficiencies, $\zeta=0$, $10^{-5}$, $3\times10^{-5}$, $10^{-4}$, $3\times10^{-4}$, $10^{-3}$, $3\times10^{-3}$, and $10^{-2}$. At the start of the calculations, the nonzero efficiencies span approximately $10^{-2}\lesssim L_{\rm AF}/L_{\rm drag}\lesssim10$, with equal powers at $\zeta\simeq8\times10^{-4}$. This sequence therefore spans cases in which accretion heating is a minor contribution to the total input and cases in which it is the dominant source. Across all eight calculations, integrating the reference accretion rate over time yields at most $0.0124\,M_{\odot}$, equivalent to 0.89\% of the NS mass and 0.15\% of the initial envelope mass. These small changes support treating both masses as fixed in the adopted accretion prescription (Appendix~\ref{app:accretion}).
\par

We treat the NS as a moving heat source within the envelope. AF and drag heating, with $L_{\rm drag}=F_Du$, are distributed over nearby shells according to a normalized Gaussian profile. For AF, this spherical average assumes that the outflow thermalizes near the orbit and neglects its directed momentum and propagation. Following  \citet{Bronner2024}, the width of the heated region scales with the local accretion scale; we set the dimensionless width factor to unity. We update both powers using the density, sound speed, and relative velocity near the moving NS. Appendix~\ref{app:implementation} describes the numerical implementation.

\subsection{Energy and Unbound-envelope Diagnostics}\label{sec:diagnostics}
We track the gravitational, internal, radial kinetic, and rotational kinetic energies of the envelope outside the helium core, measuring all changes from the first retained CE model. We also track the remaining atomic ionization energy of H and He, which is part of the EOS internal energy; its decrease measures net recombination. 
Appendix~\ref{app:energy} provides the energy definitions and full-star energy balance.

We assess the unboundness of each Lagrangian shell using two criteria based on its instantaneous local specific energy. Both criteria require outward radial motion ($v_r>0$). We define the mechanical criterion and the criterion that includes internal energy as, respectively,
\begin{align}
 \epsilon_{\rm mech,r}&=\tfrac12v_r^2+\Phi>0,\label{eq:mech}\\
 \epsilon_{\rm incl,r}&=\tfrac12v_r^2+e_{\rm int}+\Phi>0.\label{eq:incl}
\end{align}
Here, $\Phi$ includes the full spherical stellar potential, including contributions from overlying shells, and the spherically averaged companion potential. The mechanical criterion is equivalent to requiring an outward speed greater than the escape speed, $v_{\rm esc}=\sqrt{-2\Phi}$. The inclusive criterion assumes that the full EOS internal-energy reservoir is available to drive expansion, and thus gives an optimistic measure of the instantaneous energetic availability. We normalize the mass meeting each criterion by the initial envelope mass and exclude rotational kinetic energy from both radial escape criteria. Because all selected shells continue to evolve on the grid, these fractions can change as the gas accelerates, cools, or falls back.

\section{Results}\label{sec:results}
\subsection{Structural Evolution of the Envelope}\label{sec:kipp}

\begin{figure*}[t]
\centering
\includegraphics[width=\textwidth]{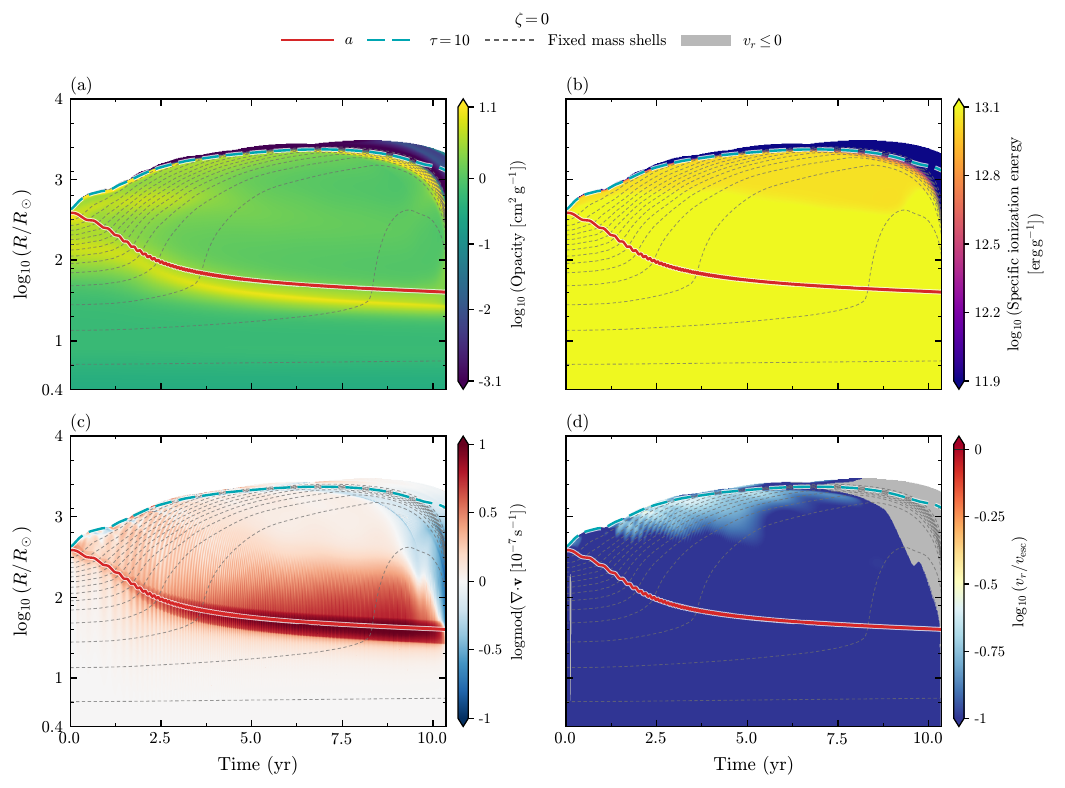}
\caption{Kippenhahn diagrams for the CE calculation without AF ($\zeta=0$). Panels (a)--(d) show opacity, the remaining specific H/He ionization energy, spherical velocity divergence, and outward radial speed relative to the escape speed. The red curve follows the NS orbit, 18 gray dashed curves follow fixed enclosed masses from $3.57$ to $10.97\,M_{\odot}$, spaced by approximately $0.435\,M_{\odot}$, and the cyan dashed curve marks optical depth $\tau=10$. Panel (c) shows $\operatorname{sgn}(x)\log_{10}(1+|x|)$  \citep{John}, where $x=(\nabla\cdot\boldsymbol v)/(10^{-7}\,\mathrm{s}^{-1})$. Panel (d) displays $\log_{10}(v_r/v_{\rm esc})$ for outward-moving gas; gray denotes $v_r\leq0$, and zero on the colorbar marks escape speed in the full potential. Colors saturate at the labeled limits; specific ionization energies above $10^{13.1}\,\mathrm{erg\,g^{-1}}$ share the upper color.}\label{fig:kipp0}
\end{figure*}

\begin{figure*}[t]
\centering
\includegraphics[width=\textwidth]{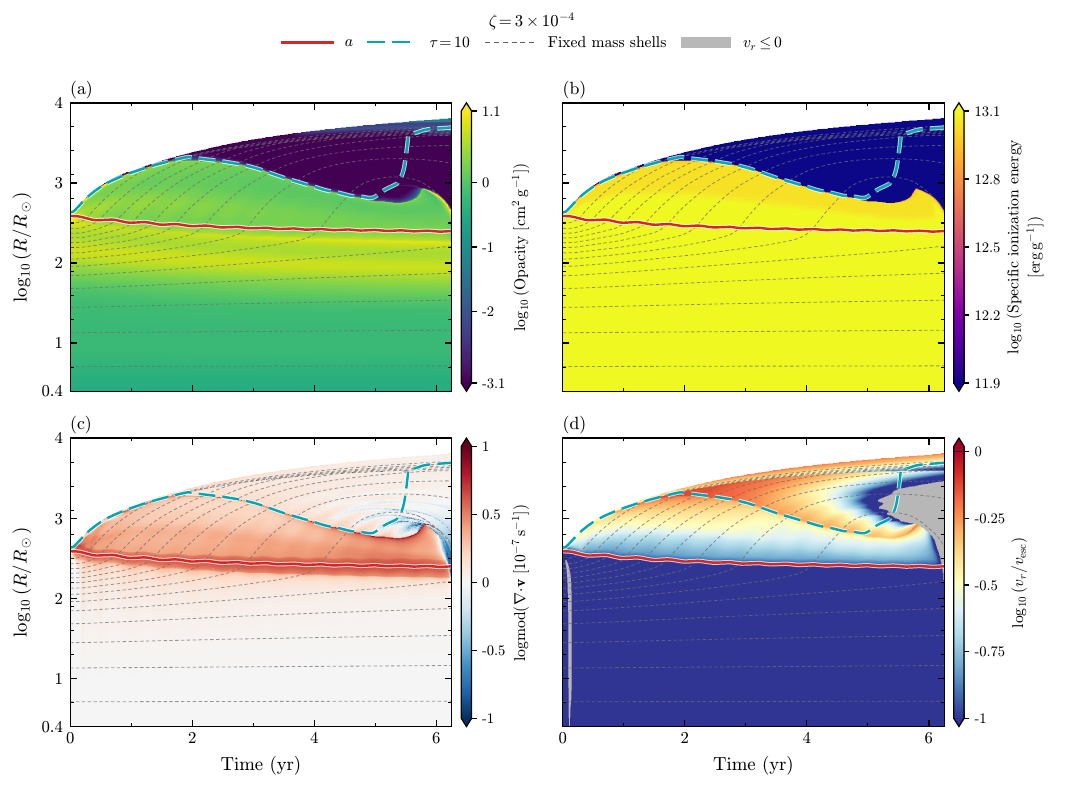}
\caption{Same as Figure~\ref{fig:kipp0}, but for $\zeta=3\times10^{-4}$, with the same 18 fixed-mass contours. Late in the calculation, inner mass contours turn toward smaller radii while the outer layers continue to expand. The $\tau=10$ contour moves outward rapidly late in the calculation.}\label{fig:kipp3}
\end{figure*}

Figures~\ref{fig:kipp0} and \ref{fig:kipp3} compare the structural and dynamical evolution of the envelope in the no-feedback model and the representative $\zeta=3\times10^{-4}$ model. The fixed-mass contours track the same stellar material as it expands and, in some layers, falls back.
\par
\par

Without AF, the NS reaches a separation of $81\,R_{\odot}$ after 3 yr, while drag heating expands the outer boundary to $1.82\times10^3\,R_{\odot}$. The envelope continues to expand beyond the shrinking orbit for several years, although its outward velocities remain below escape speed. The outer radius peaks at $3.00\times10^3\,R_{\odot}$ at 8.18 yr and then contracts. By the last saved profile, at 10.35 yr, the entire envelope is moving inward.

Relative to the $\zeta=0$ model, AF produces a more extended exterior while keeping the orbit at a larger separation. At 6 yr, the outer radius reaches $6.20\times10^3\,R_{\odot}$ with AF, compared with $2.73\times10^3\,R_{\odot}$ without it. This response depends on depth: the shell at enclosed mass $7.49\,M_{\odot}$, initially near $91\,R_{\odot}$, reaches only about $1.2\times10^3\,R_{\odot}$ with AF, compared with $2.2\times10^3\,R_{\odot}$ without AF, and begins to fall back earlier. AF keeps the heat source at larger radii, whereas the no-feedback orbit continues to deposit energy in deeper layers. Thus, the more extended exterior in the AF model coexists with less expansion of some more tightly bound material.

Both models develop positive velocity divergence above the heated region as the envelope expands (panel c). During late contraction without AF, a broad region develops negative divergence. With AF, compression is concentrated in returning inner layers, while much of the exterior continues to expand. At 6.25 yr, material near $8.0\,M_{\odot}$ moves inward at about $9.8\,\mathrm{km\,s^{-1}}$ even as its velocity divergence is positive, $4.4\times10^{-9}\,\mathrm{s^{-1}}$. Its density decreases locally during inflow because neighboring shells separate. The returning region therefore contains both compression and rarefaction, reflecting the distinct motions of adjacent layers.

The upper panels trace the thermodynamic transitions that accompany this expansion. Much of the initially ionized envelope stores about $1.4\times10^{13}\,\mathrm{erg\,g^{-1}}$ in H/He ionization energy. As expansion cools the gas through the helium and hydrogen recombination regimes, this reservoir is depleted. Helium recombines at higher temperatures, whereas hydrogen recombination depletes the reservoir farther out in the cooling envelope; the transition temperatures depend on density \citep{Lau2022b}.

After the initial expansion, low-ionization-energy gas spans a broad region in the feedback model. Without AF, the most strongly depleted region remains closer to the outer edge for much of the evolution. In the last AF profile, gas near $10\,M_{\odot}$ has cooled to about 2100 K and retains negligible atomic ionization energy. These layers continue to expand after nearly exhausting their H/He recombination reservoir, while a substantial reservoir remains in the deeper, hotter envelope.

Opacity also varies substantially across these regions. In the AF model, the loss of free electrons and changes in atomic absorption during recombination create an extended, low-opacity exterior. At still lower temperatures, however, the opacity rises: in the last AF profile it is about $6.6\times10^{-3}\,\mathrm{cm^2\,g^{-1}}$ near $10\,M_{\odot}$ and reaches approximately $0.93\,\mathrm{cm^2\,g^{-1}}$ in the outermost layer, near 1000 K. This increase is consistent with molecular and grain contributions in the adopted low-temperature equilibrium tables  \citep{Ferguson2005}.

The $\tau=10$ contour responds to changes in the opacity and density of the overlying gas. With AF, its radius falls to about $680\,R_{\odot}$ at 5 yr, then rises to $4.1\times10^3\,R_{\odot}$ by 5.6 yr as the outer boundary expands from $5.39\times10^3$ to $5.88\times10^3\,R_{\odot}$. This rapid outward shift occurs even as the total H/He ionization reservoir continues to decline. The opacity increase in the cold exterior lets the expanded layers contribute more optical depth, moving the contour outward through largely recombined gas. In the last profile, $\tau=10$ lies at approximately $4.92\times10^3\,R_{\odot}$. The mass at $\tau<1$ also decreases late in the AF calculation (Appendix~\ref{app:boundary}).

The returning inner layers lack sufficient pressure support against gravity. At 6.25 yr, the $7.49\,M_{\odot}$ shell in the AF model falls inward at approximately $40\,\mathrm{km\,s^{-1}}$, while the $10\,M_{\odot}$ shell continues outward. The returning shell lies outside the directly heated region, where the pressure gradient supplies only about 27\% of the acceleration needed to balance gravity (Appendix~\ref{app:forces}). Gravity thus drives the inward acceleration beneath the extended, cooling exterior. In both representative models, outward radial velocities remain below escape speed throughout the calculated interval.

\subsection{Energetics During the CE Phase}\label{sec:energetics}

\begin{figure*}[t]
\centering
\includegraphics[width=\textwidth]{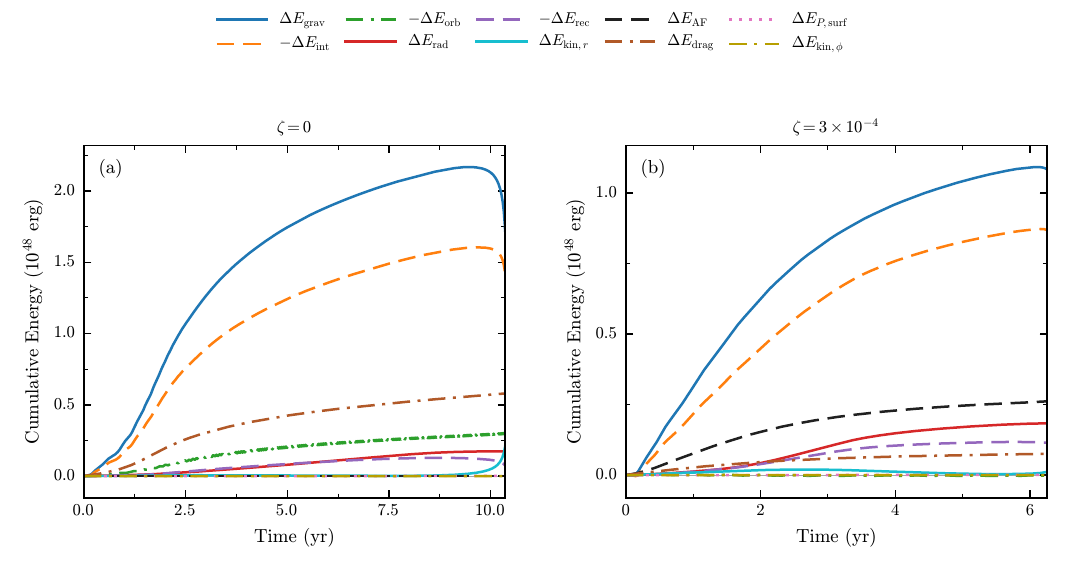}
\caption{Energy evolution for $\zeta=0$ (left) and $3\times10^{-4}$ (right), in units of $10^{48}$ erg. The envelope energies are integrated outside the helium core. The curves show the increase in gravitational energy, decreases in internal and ionization energies, changes in kinetic energies, and the cumulative heating and outer-boundary energy flows. $E_{\rm orb}$ is a circular-orbit estimate, while $E_{\rm drag}$ is the directly integrated drag heat. Signs follow the plotted labels and all changes use the first retained CE state as reference. The full-star energy balance is shown separately in Figure~\ref{fig:a3}.}\label{fig:energy}
\end{figure*}

Figure~\ref{fig:energy} compares cumulative AF and drag heating with changes in the envelope's gravitational, internal, ionization, and kinetic energies, as well as radiative losses through the outer boundary.
\par

AF initially raises the total heating, but also alters the subsequent drag. During the first 2 yr, cumulative AF-plus-drag heating in the intermediate-feedback model exceeds that in the no-feedback model. The ordering reverses near 2.05 yr, as drag continues to heat the denser gas encountered by the no-feedback orbit. By 6 yr, drag has supplied $4.63\times10^{47}$ erg without AF. With AF, drag supplies $7.5\times10^{46}$ erg and accretion supplies $2.58\times10^{47}$ erg. The reduction in drag heating exceeds the added AF input, leaving the combined heat input 28\% lower. At 6 yr the signed full-star residuals differ by $1.98\times10^{47}$ erg, more than the $1.30\times10^{47}$ erg heating difference. The global balance does not bound the effect of numerical drift on the local density and drag, so the numerical uncertainty in this measured reduction remains unquantified (Appendix~\ref{app:energy}). The circular-orbit energy estimate in Figure~\ref{fig:energy} depends on both separation and enclosed donor mass. In the AF model, the declining enclosed mass largely offsets the effect of orbital contraction on this estimate, even as drag continues to heat the moving gas.

On its first inward passage through $300\,R_{\odot}$, the no-feedback model has evolved for $0.706$ yr. The density at the NS is $3.07\times10^{-8}\,\mathrm{g\,cm^{-3}}$, and drag alone has supplied $3.45\times10^{46}$ erg. The intermediate-feedback model reaches the same separation at $1.83$ yr, with a density of $8.46\times10^{-9}\,\mathrm{g\,cm^{-3}}$. Drag has supplied $4.36\times10^{46}$ erg and accretion a further $1.43\times10^{47}$ erg. The feedback model therefore reaches this separation $1.13$ yr later, with a larger cumulative heat input ($1.87\times10^{47}$ erg), chiefly from accretion.

In both models, expansion raises the gravitational energy and lowers the internal energy. At 6 yr, the gravitational-energy increase is $1.89\times10^{48}$ erg without AF and $1.09\times10^{48}$ erg with AF; the corresponding internal-energy decreases are $1.36\times10^{48}$ and $8.70\times10^{47}$ erg. The radial kinetic energies are approximately $1.6\times10^{45}$ and $5.0\times10^{45}$ erg, respectively. The internal-energy decrease accompanies pressure work and energy transport through the envelope. The greater gravitational-energy increase without AF reflects the larger displacement of deeper mass shells. AF instead maintains a more extended exterior while leaving some tightly bound inner material at smaller radii, consistent with the different locations of continued heating in Figures~\ref{fig:kipp0} and \ref{fig:kipp3}.

Both models begin with approximately $2.48\times10^{47}$ erg in the ionization reservoir. By 6 yr, it has fallen by $1.02\times10^{47}$ erg without AF and $1.17\times10^{47}$ erg with AF, corresponding to about 41\% and 47\% of the initial value. The larger depletion with AF is consistent with the broader recombined exterior in Figure~\ref{fig:kipp3}.

By 6 yr, radiation through the outer boundary carries away $1.03\times10^{47}$ erg without AF and $1.82\times10^{47}$ erg with AF. Thus, the intermediate-feedback model radiates more energy despite receiving less cumulative AF-plus-drag heat. The wider orbit keeps the heat source farther out in the envelope, where cooling, recombination, and opacity changes affect transport to the surface. This larger radiative loss further reduces the energy retained by the AF envelope. Along with the reduced drag input, it helps explain why the gravitational-energy increase is smaller despite the larger outer radius. The inferred radiative losses and ionization-energy depletion depend on the treatment of radiation near optical depth unity and on the outer boundary condition (Appendix~\ref{app:boundary}). 
The corresponding radiative and convective energy transport is examined in Appendix~\ref{app:convection}.

Late contraction reverses the thermodynamic evolution of the no-feedback envelope. Its ionization reservoir reaches a minimum of $1.21\times10^{47}$ erg near 8.75 yr, then rises to $1.76\times10^{47}$ erg by the endpoint. The gravitational-energy increase peaks at $2.17\times10^{48}$ erg near 9.45 yr, after the outer radius turns over at 8.18 yr. These different turning times reflect how shells at different depths contribute to the mass-integrated energy. Between 9.45 and 10.35 yr, gravitational energy decreases while radial kinetic energy rises from approximately $1.6\times10^{46}$ to $1.99\times10^{47}$ erg. By 10.35 yr, all envelope gas is falling inward. Compression, partial reionization, and continued drag heating accompany the increase in internal energy. The AF model shows only a small recovery of ionization energy after about 5.74 yr, while its cold exterior remains extended.

\subsection{AF Power and Orbital Evolution}\label{sec:sequence}
\begin{figure*}[t]
\centering
\begin{minipage}[t]{0.472\textwidth}
\centering
\includegraphics[width=\linewidth]{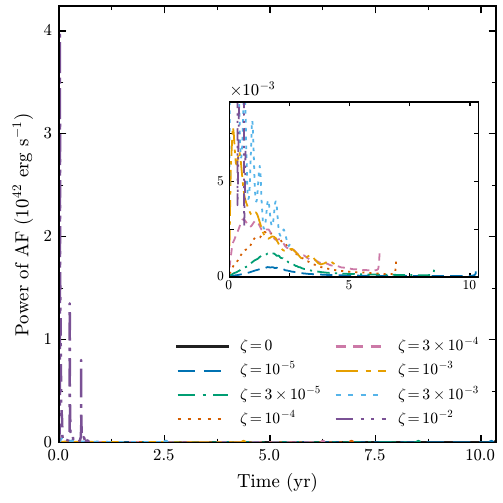}
\caption{AF power as a function of time for all eight efficiencies, in units of $10^{42}\,\mathrm{erg\,s^{-1}}$. The inset expands the lower-power range in the same units. The $\zeta=0$ curve is identically zero.}\label{fig:power}
\end{minipage}\hfill
\begin{minipage}[t]{0.472\textwidth}
\centering
\includegraphics[width=\linewidth]{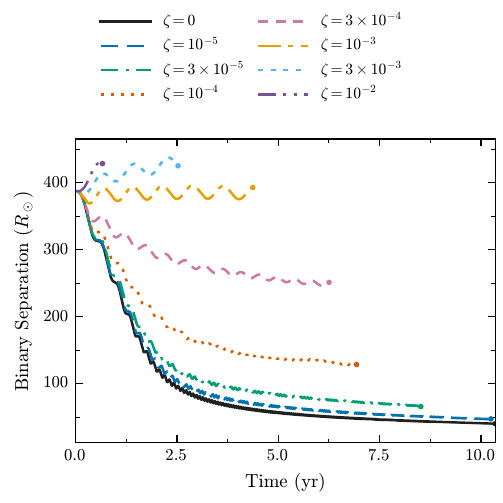}
\caption{Orbital separation for all eight efficiencies. Each curve ends at the last retained model of that calculation.}\label{fig:separation}
\end{minipage}
\end{figure*}

Figure~\ref{fig:power} shows how AF changes the accretion flow supplying its own power. The power peaks progressively earlier as the efficiency increases: near 0.57, 0.14, 0.05, and 0.017 yr for $\zeta=3\times10^{-4}$, $10^{-3}$, $3\times10^{-3}$, and $10^{-2}$, respectively. Stronger initial heating expands the gas around the NS earlier, reducing the density and subsequent accretion supply. At lower efficiencies, the NS penetrates farther into the envelope, allowing the reference accretion rate to rise for longer before expansion reduces it.
\par

Despite their different efficiencies, several models reach similar powers at later times. At 2 yr, the $\zeta=10^{-4}$, $3\times10^{-4}$, and $10^{-3}$ models all have $L_{\rm AF}\simeq(1.8$--$2.0)\times10^{39}\,\mathrm{erg\,s^{-1}}$. The local density in the $10^{-3}$ model is about 27 times lower than in the $10^{-4}$ model, partly offsetting its larger $\zeta$; differences in relative velocity and accretion coefficients also contribute. The instantaneous power therefore reflects the density and orbital position established by the preceding feedback, which accounts for the convergence of these curves.

The highest-efficiency model develops three prominent bursts near 0.017, 0.25, and 0.52 yr; the first reaches approximately $4.0\times10^{42}\,\mathrm{erg\,s^{-1}}$. The bursts coincide with transitions into subsonic flow as the heated envelope accelerates and the relative velocity changes. In this regime, the reference rate follows the Bondi-normalized low-Mach prescription, which supplies about 80\% of the integrated AF energy in this calculation. This prescription replaces the small-sink correction used for the stratified supersonic rate, contributing to the large burst amplitudes (see also Appendix~\ref{app:accretion}). The burst timing follows the changing relative flow, while their amplitudes depend on the adopted accretion prescription.

The intermediate-feedback model also shows a modest late recovery in accretion power. From 6 yr to the last retained state at 6.25 yr, $L_{\rm AF}$ rises from approximately $3.3\times10^{38}$ to $1.4\times10^{39}\,\mathrm{erg\,s^{-1}}$. Over the same interval, the density at the companion increases by a factor of about 1.8, the Mach number falls from 2.09 to 1.32, and the nearby radial flow turns inward. Returning gas replenishes the local supply, while the changing flow conditions alter the fitted accretion rate. This recovery remains on the supersonic branch and accompanies contraction of the inner envelope beneath the expanding exterior. A detailed quantitative analysis of the AF-to-drag power ratio and its dependence on the relevant coefficients is provided in Appendix~\ref{app:diagnostics} (see Figure~\ref{fig:a1} and Equation~\ref{eq:ratio}). 

Figure~\ref{fig:separation} shows the corresponding orbital evolution. Stronger feedback generally keeps the NS at a larger separation. At 3 yr, the separations are $80.7\,R_{\odot}$ without AF and $271.8\,R_{\odot}$ with intermediate AF. The gas density encountered by the NS in the feedback model is about 17 times lower, and the drag power is about eight times smaller. The relative speeds are approximately 135 and $81\,\mathrm{km\,s^{-1}}$, respectively. Under the adopted supersonic prescription, the lower relative speed increases gravitational focusing and partly offsets the density reduction. At this epoch, the local gas-to-orbit angular-frequency ratios are $2.34\times10^{-3}$ without AF and $1.07\times10^{-2}$ with AF, so the azimuthal relative speed remains close to the orbital speed in both models (Figure~\ref{fig:a6}(f)). The lower density reflects both envelope expansion and the NS remaining outside the denser layers reached by the no-feedback orbit. This coupled structural and orbital response reduces the drag heating shown in Figure~\ref{fig:energy}. By 6 yr, the separations are $52.0$ and $247.6\,R_{\odot}$ without and with AF, respectively. By this age the orbits have lost 72\% and 34\% of their initial specific angular momentum, respectively. The gas receives no orbital torque in these calculations. Transferring angular momentum to it would change the relative speed entering both drag and accretion, making the predicted separation contrast uncertain (Appendix~\ref{app:angular}).

Table~\ref{tab:common} compares all eight models at $0.66425$ yr, the last time available for every calculation. The separation increases with feedback efficiency, while the density at the NS decreases. Accretion power therefore depends on both $\zeta$ and the local flow produced by the preceding evolution.

The three highest-efficiency models undergo temporary orbital expansion. For $\zeta=10^{-2}$, the separation grows from $387.1$ to $429.7\,R_{\odot}$. During this excursion, the enclosed donor mass drops from $11.19$ to $10.18\,M_{\odot}$, while the specific orbital angular momentum decreases by 0.57\%. The declining enclosed mass weakens gravity relative to centrifugal support and accounts for most of the outward motion. As the envelope expands, gas moves across the orbit to larger radii, reducing the mass that contributes to the inward gravitational force. Radial drag from the expanding gas supplies a smaller additional outward impulse. The orbit resumes contraction before the calculation ends; Appendix~\ref{app:forces} gives the integrated force contributions.

The local osculating eccentricity remains below 0.074 in all eight calculations. It is evaluated from the instantaneous relative position and velocity using $G[M_{\rm enc}(a)+M_{\rm NS}]$ as the gravitational parameter. For $\zeta\leq3\times10^{-4}$, the eccentricity maximum occurs during inward motion; in the three higher-efficiency models, it occurs during temporary orbital expansion. In the latter cases, the radial excursions accompany the outward redistribution of envelope mass and the associated reduction in the gravitational force on the companion.

\begin{table*}[t]
\centering
\caption{Comparison of All Eight Models at $t=0.66425$ yr\label{tab:common}}
\small
\begin{tabular*}{\textwidth}{@{\extracolsep{\fill}}lccccc@{}}
\toprule
$\zeta$ & $a$ & $\rho(a)/\rho^{(0)}(a^{(0)})$ & $E_{\rm AF}$ & $E_{\rm drag}$ & $f_{\rm mech,r}$ \\
 & ($R_{\odot}$) & & ($10^{47}$ erg) & ($10^{47}$ erg) & \\
\midrule
$0$ & 307.13 & 1.0000 & 0.0000 & 0.3201 & 0.0000\\
$10^{-5}$ & 309.02 & 0.9573 & 0.0196 & 0.3134 & 0.0000\\
$3\times10^{-5}$ & 312.68 & 0.8797 & 0.0577 & 0.3008 & 0.0000\\
$10^{-4}$ & 324.36 & 0.6693 & 0.1801 & 0.2626 & 0.0000\\
$3\times10^{-4}$ & 349.96 & 0.3604 & 0.4724 & 0.1900 & 0.0000\\
$10^{-3}$ & 391.05 & 0.1245 & 1.2270 & 0.0963 & 0.0526\\
$3\times10^{-3}$ & 413.56 & 0.0606 & 2.8954 & 0.0502 & 0.1338\\
$10^{-2}$ & 428.49 & 0.0193 & 21.1942 & 0.0206 & 0.1498\\
\bottomrule
\end{tabular*}
\par\smallskip
\noindent\parbox{\textwidth}{\footnotesize\textit{Note.} Values are interpolated at the last time shared by all eight calculations. Superscript $(0)$ denotes the no-feedback model. Each density is sampled at the NS position in its own model. The heating integrals start at CE initialization. $f_{\rm mech,r}$ is the envelope mass fraction satisfying Equation~\ref{eq:mech} with $v_r>0$.}
\end{table*}

The calculations span 0.66--10.35 yr. Five stop when a density inversion invalidates the adopted local-flow prescription; the three highest-efficiency models stop at the minimum numerical timestep. Table~\ref{tab:coverage} lists the stopping times and separations. Every calculation ends while the NS remains embedded.

\subsection{Envelope Unbinding}\label{sec:fractions}

\begin{figure*}[t]
\centering
\includegraphics[width=\textwidth]{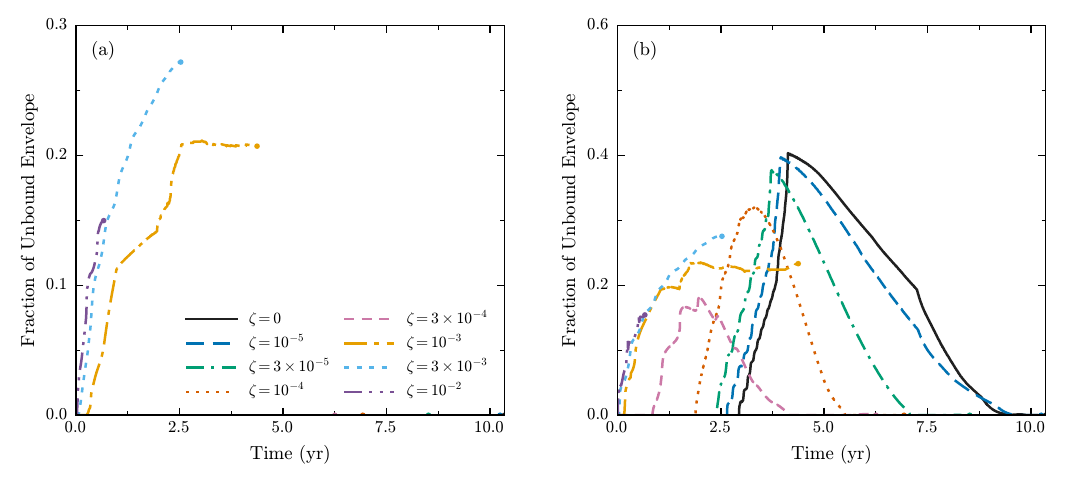}
\caption{Instantaneous unbound-envelope fractions using the mechanical criterion (left, Equation~\ref{eq:mech}) and the criterion including internal energy (right, Equation~\ref{eq:incl}). Both require outward motion and use the full stellar-plus-companion potential.}\label{fig:fractions}
\end{figure*}

At the common time listed in Table~\ref{tab:common}, Figure~\ref{fig:fractions} shows that none of the five models with $\zeta\leq3\times10^{-4}$ has a mechanically unbound envelope fraction. The fractions in the three higher-efficiency models are approximately 5\%, 13\%, and 15\%. When internal energy is included, the corresponding fractions are about 14\%, 16\%, and 15\%. The difference between the two criteria decreases from 9.2 percentage points at $\zeta=10^{-3}$ to 0.46 percentage points at $\zeta=10^{-2}$. Thus, in the highest-efficiency model, nearly all outward-moving mass counted by the inclusive criterion already has positive mechanical energy. Strong AF drives part of the exterior above escape speed, while most of the envelope remains below it.

\par

The mechanically unbound fractions in the $\zeta=10^{-3}$ and $3\times10^{-3}$ models peak at approximately 21\% and 27\%, respectively, during calculations lasting 4.37 and 2.53 yr. For $\zeta=10^{-3}$, the fraction peaks near 3.05 yr, well after the AF power maximum at 0.143 yr. By then, about 91\% of the accumulated AF energy has been deposited after that power maximum. Continued heating and the ensuing expansion therefore sustain growth of the mechanically unbound region for several years.

Between 2 and 3.05 yr in the $\zeta=10^{-3}$ model, the mechanical fraction rises from about 15\% to 21\%, while the inclusive fraction falls slightly, from about 23\% to 22\%. Over this interval, the envelope's radial kinetic energy decreases from $4.97\times10^{46}$ to $4.39\times10^{46}$ erg as its gravitational energy increases. This behavior is consistent with expanding material moving into regions with lower escape speeds while energy is redistributed through the envelope. The narrowing gap between the two fractions tracks the growth of the outward-moving component with positive mechanical energy.

The mechanically unbound fraction in the $\zeta=3\times10^{-3}$ model continues to grow through most of the retained interval; both this model and the $10^{-3}$ model receive their AF energy on the fitted supersonic branch. The highest-efficiency calculation ends earlier, at 0.66425 yr, with a mechanical fraction of about 15\%. In its last saved profile, at $t=0.65575$ yr, approximately 99\% of the gas outside the companion's orbit, or $1.24\,M_{\odot}$, is moving outward above escape speed. The remaining $1.6\times10^{-2}\,M_{\odot}$ below escape speed lies between the orbit, at approximately $429\,R_{\odot}$, and the inner edge of the outward-moving gas above escape speed, at approximately $538\,R_{\odot}$. This exterior mass below escape speed has grown from $6.7\times10^{-3}\,M_{\odot}$ over the preceding 0.03 yr as gas from smaller radii continues to flow outward across the orbit. At the common comparison time, this model has received $2.12\times10^{48}$ erg from AF, about seven times the input in the $\zeta=3\times10^{-3}$ model, yet the mechanically unbound fractions in the two models are 15\% and 13\%, respectively. Radiation through the outer boundary carries away $1.48\times10^{48}$ erg, and the envelope's radial kinetic energy has increased by $5.38\times10^{47}$ erg. Thus, the much larger AF input coincides with substantial radiative losses under the adopted outer-boundary and transport prescriptions and rapid outward motion of the exterior, while most of the more deeply bound envelope remains below escape speed. At this early comparison time, the fractional increase in mechanically unbound mass is much smaller than that in deposited AF energy. All shells remain on the grid, so the mass above escape speed is an instantaneous measure and its eventual escape is undetermined.

In both representative models, outward-moving gas remains below escape speed throughout. The inclusive criterion nevertheless yields a temporary nonzero fraction before declining to zero. This fraction peaks at about 40\% near 4.12 yr without AF and at 18\% near 1.99 yr with intermediate feedback. The larger peak without AF accompanies deeper heating and greater displacement of inner material, whereas AF produces a more extended, cooler exterior. As the envelopes cool and some layers fall back, the inclusive fractions decline. The no-feedback envelope eventually moves entirely inward. In the intermediate-feedback model, about two-thirds of the envelope is still moving outward at the last saved epoch, although neither criterion identifies any of it as unbound. A substantial bound outflow therefore persists at the end of this calculation. Its expansion lowers the density around the companion and weakens drag while the gas remains bound, linking the wider orbit to envelope redistribution even at efficiencies that produce no mechanical unbinding.

\section{Discussion and Conclusions}
\label{sec:discussion}
\label{sec:conclusions}
\label{sec:coupled}
\label{sec:fate}
\label{sec:efficiency}
\label{sec:angular}
\label{sec:robustness}

AF modifies orbital decay by changing the structure of the envelope around the companion. Initial AF heating expands the surrounding gas and lowers its density, weakening both subsequent accretion and hydrodynamic drag. The companion therefore remains farther from the dense interior. In the intermediate-feedback model, the separation after 6 yr is nearly five times that in the no-feedback model, even though the cumulative AF-plus-drag heating is 28\% lower. The numerical uncertainty in this heating difference remains unquantified (Section~\ref{sec:energetics}), and omitting orbital torque transfer to the gas makes the separation contrast uncertain. The reduction in drag heating exceeds the added accretion input. Because the expanded gas remains below escape speed, AF can slow the inspiral through redistribution of bound material without ejecting the envelope.

Accretion-driven envelope inflation was explored in early 1D calculations \citep{Taam1978,Podsiadlowski2001}, and \citet{Grichener2021} showed that this expansion reduces the density supplying accretion. Appendix~\ref{app:accretion} compares our heating efficiency with their jet efficiency on the same local BHL normalization. The jet-feedback mechanism \citep{Soker2004} and 3D jet simulations  \citep[e.g.,][]{Shiber2019,Diego2022,Zou2022} have also linked accretion-powered outflows to envelope expansion, mass ejection, and slower inspiral. In global 3D simulations with NS jets, \citet{Gurjar2026} found a modest reduction in drag and in the rate of orbital energy transfer to the envelope. About twice as much mass became unbound as in their jet-free run over the same interval. Here, we follow how the evolving orbit couples the density response to both heat sources and changes their deposition depth.

The radial distribution of heating helps determine which layers expand most strongly. AF keeps the heat source at larger radii, producing a cooler, more extended exterior while some deeper layers expand less than in the no-feedback model. By contrast, the no-feedback orbit penetrates denser, more tightly bound material and produces a larger increase in the envelope's gravitational energy. With AF, radiative losses through the outer boundary are greater, and a broader exterior region recombines. The sizes of these contrasts depend on the adopted transport and boundary prescriptions near optical depth unity. In the coldest outer layers, the opacity subsequently rises and the $\tau=10$ contour moves outward.
At the common ages of 3 and 6 yr, radiative transport dominates net energy removal from the directly heated region in both representative models, while convection transports substantial energy through the expanded layers farther out. In the intermediate-feedback model, returning material lacks sufficient pressure support to balance gravity even as more distant layers continue to expand.

The orbital and unbinding responses span different ranges of feedback efficiency. None of the five models with $\zeta\leq3\times10^{-4}$ has material that meets the radial mechanical escape criterion, although the orbital separation increases progressively with feedback strength. At higher efficiencies, some exterior material moves outward with positive mechanical energy. In the $\zeta=10^{-3}$ model, the mechanically unbound fraction continues to increase for several years after the initial AF-power maximum, reaching a peak near 3.05 yr as heating and expansion continue. At the highest efficiency, substantial radiative losses and rapid outward motion of the exterior accompany only a modest increase in the unbound fraction at the common comparison time. A similar separation between orbital and ejecta responses appears in the radiation-hydrodynamic calculations of \citet{Lau2025}, which omitted recombination energy: radiation substantially reduced the ejected mass while changing the separation at the end of the dynamical plunge-in much less.

In the classical $\alpha_{\rm CE}$ formalism, the binding energy of the ejected material is related to the orbital energy released between the initial and final configurations through an ejection efficiency \citep{Webbink1984}. The inferred binding energy therefore depends on the adopted remnant mass: the remnant may retain part of the original hydrogen-rich envelope, and the extent of stripping is constrained by the star's structural response to mass loss and subsequent thermal readjustment \citep{Ivanova2013}. Our results show that accretion heating and orbital dissipation are coupled through the envelope's structural response. AF expands and dilutes the gas around the companion, reducing subsequent drag heating. In the intermediate-feedback model, the reduction in accumulated drag heat exceeds the added accretion heat over the first 6 yr, so the combined heat input is lower. The contribution of AF to the energy budget thus depends on the accompanying change in orbital dissipation, not only on the accretion power itself. The slower inspiral also keeps the heat source farther from the tightly bound interior. At high feedback efficiencies, outward redistribution of envelope mass weakens the gravitational force on the companion enough to produce temporary orbital expansion despite continued angular-momentum loss.

Envelope unbinding likewise depends on where heat is deposited and how it is subsequently transported. At the common comparison time, increasing the feedback efficiency from $\zeta=3\times10^{-3}$ to $10^{-2}$ raises the combined AF and drag heating by a factor of 7.2, whereas the mechanically unbound envelope fraction increases only from 13.38\% to 14.98\% (Table~\ref{tab:common}). In the strongest-feedback model, nearly all of the gas exterior to the companion's orbit is moving outward above escape speed in the last saved profile, while most of the deeper envelope remains below this threshold. The large heat input coincides with substantial radiative losses under the adopted boundary treatment and rapid outward motion of the exterior. Thus, the amount of mass reaching escape speed depends on the deposition depth, the binding-energy profile, and energy transport through the expanding envelope, not simply on the total energy deposited. A prescription that includes AF should evolve the accretion input and orbital dissipation together and account for these spatial and transport effects when estimating the effective ejection efficiency.

The quantitative response is specific to the binary and prescriptions studied here. The intermediate-feedback model and the $\zeta=10^{-3}$ and $3\times10^{-3}$ models receive all their AF energy in the fitted supersonic regime. At $\zeta=10^{-2}$, the Bondi-normalized low-Mach prescription supplies about 80\% of the AF energy and shapes the early bursts. The subsonic rate omits both the sink-size factor $\xi$ and the suppression of accretion by density stratification. The two prescriptions join smoothly despite their different normalizations. Both representative orbits remain on the supersonic branch throughout the six-year heating comparison. Spherical heat deposition averages over the angular structure of accretion-powered outflows; disk formation and jet propagation require multidimensional calculations. Our calculations include internal angular-momentum transport but omit transfer of the orbital drag torque to the gas. Including this torque would couple envelope rotation to the relative velocity entering both the accretion and drag prescriptions. Radiative losses are treated with flux-limited transport and a blackbody outer boundary. Improved treatments of outflow geometry, torque deposition, and radiation through the extended exterior will be needed to determine how much envelope mass ultimately escapes.

For the binary considered here, AF regulates the supply and location of heating through the coupled evolution of the envelope and orbit. In the intermediate-feedback model, it slows the inspiral by redistributing bound gas, and the reduction in drag heating is large enough to lower the combined heat input by 6 yr. At higher efficiencies, some gas reaches escape speed, but the instantaneous mechanically unbound fraction depends on how energy is deposited, retained, and transported through the envelope. These results show that the effect of AF on envelope ejection cannot be assessed from the accretion input alone: it also modifies orbital dissipation, heating depth, and energy transport. This coupling provides physical constraints for incorporating accretion energy into prescriptions for CE evolution.

\par

\begin{acknowledgments}
We thank the referee for constructive suggestions that helped improve this paper. Z.W. thanks Aldana Grichener for guidance on modifying certain subroutines within MESA files and Tassos Fragos, V. A. Bronner and Sarika Su for insightful discussions. This work was supported by the National Key Research and Development Program of China (grant Nos 2023YFA1607902 and 2021YFA0718500), and the Natural Science Foundation of China (Nos 12633010 and 12121003).
The simulation code and input files are available on Zenodo (\url{https://doi.org/10.5281/zenodo.23879056}).
\end{acknowledgments}
\software{MESA (version 12115; \citealt{Paxton2011,Paxton2013,Paxton2015,Paxton2018,Paxton2019,Jermyn2023})}

\clearpage
\restartappendixnumbering
\appendix
\section{Numerical Details and Supplementary Diagnostics}\label{app:diagnostics}

\subsection{Pre-CE Evolution and Choice of the Starting Model}\label{app:prece}

\begin{figure}[!htbp]
\centering
\includegraphics[width=\textwidth,height=.72\textheight,keepaspectratio]{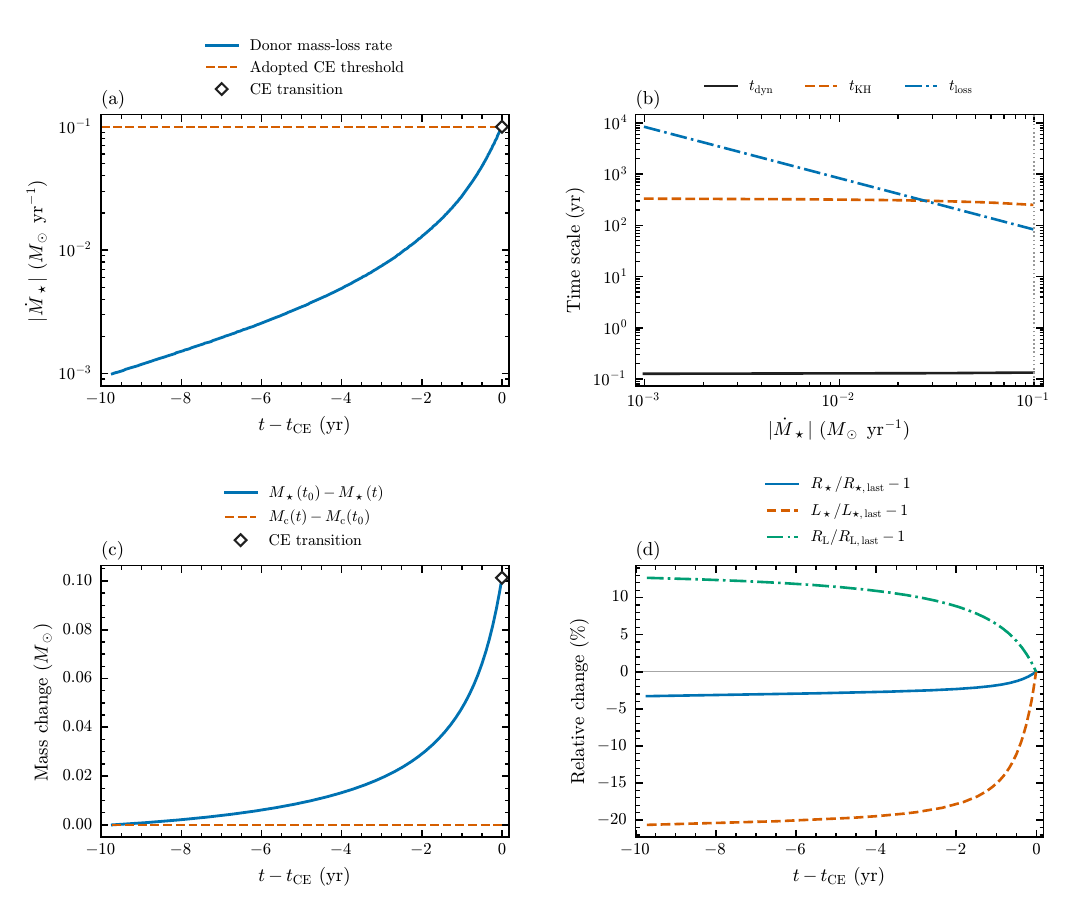}
\caption{Pre-CE evolution approaching the adopted starting point. (a) Net donor mass-loss rate, including winds, and the RLO threshold. The open diamond marks the RLO evaluation that triggers the CE transition. (b) Global dynamical, Kelvin--Helmholtz, and envelope mass-loss times. (c) Donor mass removed since the first displayed state and the corresponding core-mass change; the open diamond gives the saved transition mass. (d) Donor radius, luminosity, and Roche-lobe radius relative to their values in the last pre-CE history model. Time zero is the saved transition, 0.01 yr after the last history model. This densely sampled continuation supplies the pre-CE comparison; the eight CE initial conditions are listed in Table~\ref{tab:onset}.}\label{fig:a8}
\end{figure}

\begin{figure}[!tp]
\centering
\includegraphics[width=\textwidth,height=.82\textheight,keepaspectratio]{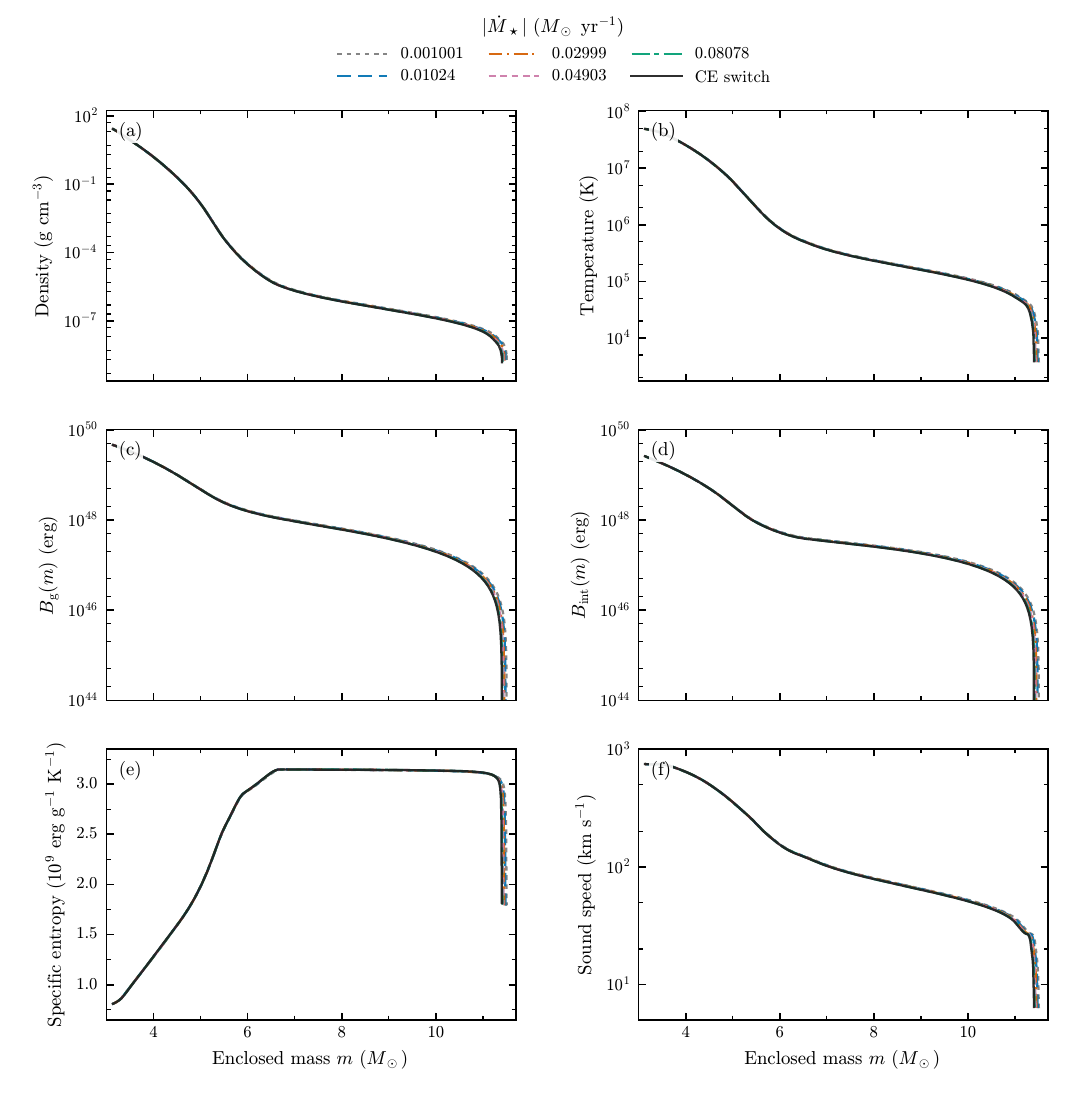}
\caption{Pre-CE envelope structure and binding energy. The key gives the net donor loss rates of earlier saved states in $M_{\odot}\,\mathrm{yr}^{-1}$; black denotes the pre-reset CE transition. Panels (a) and (b) show density and temperature. Panels (c) and (d) show the cumulative binding of the material exterior to $m$, using gravity alone and including EOS internal energy, respectively (Equation~\ref{eq:prece_binding}). Panels (e) and (f) show specific entropy and sound speed. All panels use the same enclosed-mass coordinate. Each profile includes its own complete envelope outside the common core boundary. Whole-envelope energies and conditions at the insertion radius are given in Table~\ref{tab:prece}.}\label{fig:a9}
\end{figure}

We follow the evolution toward the adopted CE starting point with a separate pre-CE continuation, limiting the time step to at most 0.01 yr near the transition. Figure~\ref{fig:a8} tracks the donor's final rise in mass-loss rate. The reference profile shown in Figure~\ref{fig:a9} was saved in this separate continuation before CE rotation
and heating were initialized; it has $M_\star=11.405\,M_{\odot}$, $M_{\rm c}=3.135\,M_{\odot}$, and $R_\star=430.72\,R_{\odot}$. The common initial state adopted for all eight CE calculations is listed in Table~\ref{tab:onset}.

The final rise in the net donor loss rate, from $0.01\,M_{\odot}\,\mathrm{yr}^{-1}$ to $0.0991\,M_{\odot}\,\mathrm{yr}^{-1}$, takes 2.426 yr. During this interval, the donor expands from about 420 to $431\,R_{\odot}$ as its Roche-lobe radius shrinks from 401 to $366\,R_{\odot}$. The fractional overflow grows from 4.7\% to 17.5\%, accompanying the accelerating mass transfer. The adopted threshold therefore selects a rapidly evolving stage before substantial envelope removal.

Figure~\ref{fig:a8}(b) places the evolution in relation to the global dynamical and Kelvin--Helmholtz times and the instantaneous envelope mass-loss time,
\begin{equation}
t_{\rm dyn}=\sqrt{\frac{R_\star^3}{GM_\star}},\quad
t_{\rm KH}=\frac{GM_\star^2}{R_\star L_\star},\quad
t_{\rm loss}=\frac{M_{\rm env}}{|\dot M_\star|}.
\end{equation}
At the last pre-CE state, these times are 0.1336, 250.7, and 83.4 yr, respectively. The local growth time of the mass-loss rate, inferred from its fractional rate of increase, is about 0.8 yr. The rate thus evolves over several dynamical times, whereas the final rise spans only about 1\% of the global Kelvin--Helmholtz time. The donor can respond mechanically during this interval, while global thermal readjustment remains much slower. The mass-loss rate at this stage is about 2.2 times the
donor's global thermal mass-loss rate, $M_\star/t_{\rm KH}$.

Only $0.0762\,M_{\odot}$, less than 1\% of the envelope, is removed during this final rise, and the core mass remains essentially unchanged. Relative to the state at $0.01\,M_{\odot}\,\mathrm{yr}^{-1}$, the donor's radius increases by 2.51\% and its luminosity by 22.6\%. This luminosity change indicates an appreciable surface response, consistent with the ability of giant-star surface layers to adjust faster than the global Kelvin--Helmholtz time  \citep{Pavlovskii2015}. Figure~\ref{fig:a9} traces the structural response with density, temperature, entropy, sound speed, and cumulative binding-energy profiles.

We calculate the cumulative binding energies of the material exterior to enclosed mass $m$,
\begin{equation}
\begin{aligned}
B_{\rm g}(m)&=\int_m^{M_\star}\frac{Gm'}{r(m')}\,\mathrm{d}m',\\
B_{\rm int}(m)&=\int_m^{M_\star}\left[\frac{Gm'}{r(m')}-e_{\rm int}(m')\right]\,\mathrm{d}m'.
\end{aligned}\label{eq:prece_binding}
\end{equation}
Both quantities are positive for bound material. $B_{\rm g}$ is the magnitude of the donor's gravitational binding energy, while $B_{\rm int}$ accounts for the full EOS internal energy. Each integral extends to the surface of the corresponding profile. Evaluating the integrals at the common core boundary, $M_{\rm c}=3.135\,M_{\odot}$, gives the binding energies of the complete envelope. At the transition, $B_{\rm g}(M_{\rm c})=4.588\times10^{49}$ erg and $B_{\rm int}(M_{\rm c})=2.577\times10^{49}$ erg. These pre-CE values describe the donor before the companion is inserted and exclude kinetic and enthalpy terms.
\par
\begin{table*}[t]
\centering
\caption{Pre-CE Binding Energies and Conditions at the Insertion Radius\label{tab:prece}}
\small
\begin{tabular*}{\textwidth}{@{\extracolsep{\fill}}ccccccc@{}}
\toprule
$|\dot M_\star|$ & $t_{\rm h}-t$ & $\delta B_{\rm g}$ & $\delta B_{\rm int}$ & $B_{\rm int}(m_{0.9R})$ & $\delta\rho_{0.9R}$ & $\delta c_{s,0.9R}$\\
($M_{\odot}\,\mathrm{yr}^{-1}$) & (yr) & (\%) & (\%) & ($10^{45}$ erg) & (\%) & (\%)\\
\midrule
0.00100 & 9.69 & 0.2142 & 0.1350 & 8.027 & +27.98 & +3.10\\
0.01024 & 2.38 & 0.0895 & 0.0511 & 7.848 & +23.58 & +2.51\\
0.02999 & 0.91 & 0.0493 & 0.0269 & 7.496 & +17.44 & +1.86\\
0.04903 & 0.48 & 0.0311 & 0.0167 & 7.187 & +12.33 & +1.34\\
0.08078 & 0.13 & 0.0102 & 0.0054 & 6.698 & +4.48 & +0.51\\
\bottomrule
\end{tabular*}
\par\smallskip
\noindent\parbox{\textwidth}{\footnotesize\textit{Note.} Rates refer to the earlier saved profiles, and subscript h denotes the pre-reset transition structure. For the complete envelope, $\delta B=100[B(M_{\rm c})/B_{\rm h}(M_{\rm c})-1]$. The final three columns refer to each profile's own insertion radius, $0.9R_\star$, with $m_{0.9R}$ its enclosed mass. At the transition, $B_{\rm int}(m_{0.9R})=6.413\times10^{45}$ erg, $\rho_{0.9R}=8.964\times10^{-9}\,\mathrm{g\,cm^{-3}}$, and $c_{s,0.9R}=23.69\,\mathrm{km\,s^{-1}}$; the relative density and sound-speed differences use these reference values.}
\end{table*}

In the saved profile near $0.01\,M_{\odot}\,\mathrm{yr}^{-1}$, the full-envelope gravitational binding energy and internal energy exceed their transition values by 0.0895\% and 0.1387\%, respectively; when internal energy is included in the binding energy, the difference is 0.0511\%. The entropy profiles are also similar, with a mass-weighted median difference of 0.0284\% over their shared envelope interval. Density and temperature remain close across most of the envelope. Thus, the higher surface luminosity and modest radius increase occur alongside only limited thermal restructuring of the bulk envelope during the final rise in RLO.

The strongly bound layers near the core dominate the complete-envelope integral. Farther out, $B_{\rm int}(m)$ at $m=6$ and $8\,M_{\odot}$ differs between the earlier profile and the transition profile by approximately 2.0\% and 3.5\%, respectively. The material above each profile's insertion radius contains 0.095 and $0.081\,M_{\odot}$, with binding energies of $7.85\times10^{45}$ and $6.41\times10^{45}$ erg. The outermost layers therefore respond more strongly as the system approaches the switch, while the binding of most of the envelope changes little. Table~\ref{tab:prece} summarizes both the complete-envelope integrals and the conditions above the insertion radius.

At the insertion radius, the earlier profile has a density about 24\% higher and a sound speed about 2.5\% higher than the transition profile. At fixed relative velocity and fitting coefficients, both heating powers scale linearly with density, so this shared density factor cancels in their ratio (Equation~\ref{eq:ratio}). Differences in the initial outer layers may still shift the early heating power and adjustment time. The sensitivity of the subsequent CE tracks to the switching rate and to the assumed initial spin remains untested.

\par
\par

\clearpage
\subsection{Drag and Reference Accretion Rate}\label{app:accretion}

For comparison, we calculate the Bondi--Hoyle--Lyttleton (BHL) focusing radius and mass flux  \citep{Hoyle1939,Bondi1944},
\begin{equation}
R_{\rm BHL}=\frac{2GM_{\rm NS}}{u^2+c_s^2},\qquad
\dot M_{\rm BHL}=\frac{4\pi(GM_{\rm NS})^2\rho}{(u^2+c_s^2)^{3/2}}.\label{eq:bhl}
\end{equation}

For $\mathcal{M}=u/c_s\geq1.15$, the reference accretion rate is
\begin{equation}
\begin{aligned}
\dot M_{\rm ref}
  &= \xi C_{a,0.05}\pi R_{\rm HL}^{2}\rho u,\\
\xi
  &= \left(\frac{R_{\rm NS}}{0.05R_{\rm HL}}\right)^{0.33},
\end{aligned}
\label{eq:mdot_supersonic}
\end{equation}
where $R_{\rm HL}=2GM_{\rm NS}/u^{2}$ and $C_{a,0.05}$
is the dimensionless accretion coefficient calibrated at
a sink radius of $0.05R_{\rm HL}$.
\par

The accretion and drag coefficients are taken from the stratified-flow simulations of \citet{De2020}, which extend the approach of  \citet{MacLeod2015}. We interpolate between their $\gamma=4/3$ and $5/3$ fits using the local EOS exponent $\Gamma_1$, assigning a weight $3\Gamma_1-4$ to the $5/3$ fit. For $\Gamma_1<4/3$, we use the $4/3$ endpoint, following  \citet{Holgado2021}. The factor $\xi$ extrapolates from the simulated sink size to the NS radius; this unresolved range is a source of uncertainty in $\dot M_{\rm ref}$.

For $\mathcal M\leq1$ we use
\begin{equation}
\begin{aligned}
\dot M_{\rm ref}&=\lambda(\Gamma_1)\dot M_{\rm BHL},\\
\lambda(\gamma)&=\frac14\left(\frac{2}{5-3\gamma}\right)^{(5-3\gamma)/[2(\gamma-1)]},
\end{aligned}\label{eq:subsonic}
\end{equation}
with the endpoint limits of \citet{Bondi1952}. This prescription approximates the thermodynamics with a local polytropic exponent while retaining the BHL velocity dependence. We join the low- and high-Mach accretion prescriptions over $1<\mathcal M<1.15$ using a positive, continuously differentiable interpolation in logarithmic rate. The drag force uses a separate smooth transition from the \citet{Ostriker1999} formula over $0.9<\mathcal M<1.15$.

\begin{figure}[!htbp]
\centering
\includegraphics[width=\textwidth,height=.77\textheight,keepaspectratio]{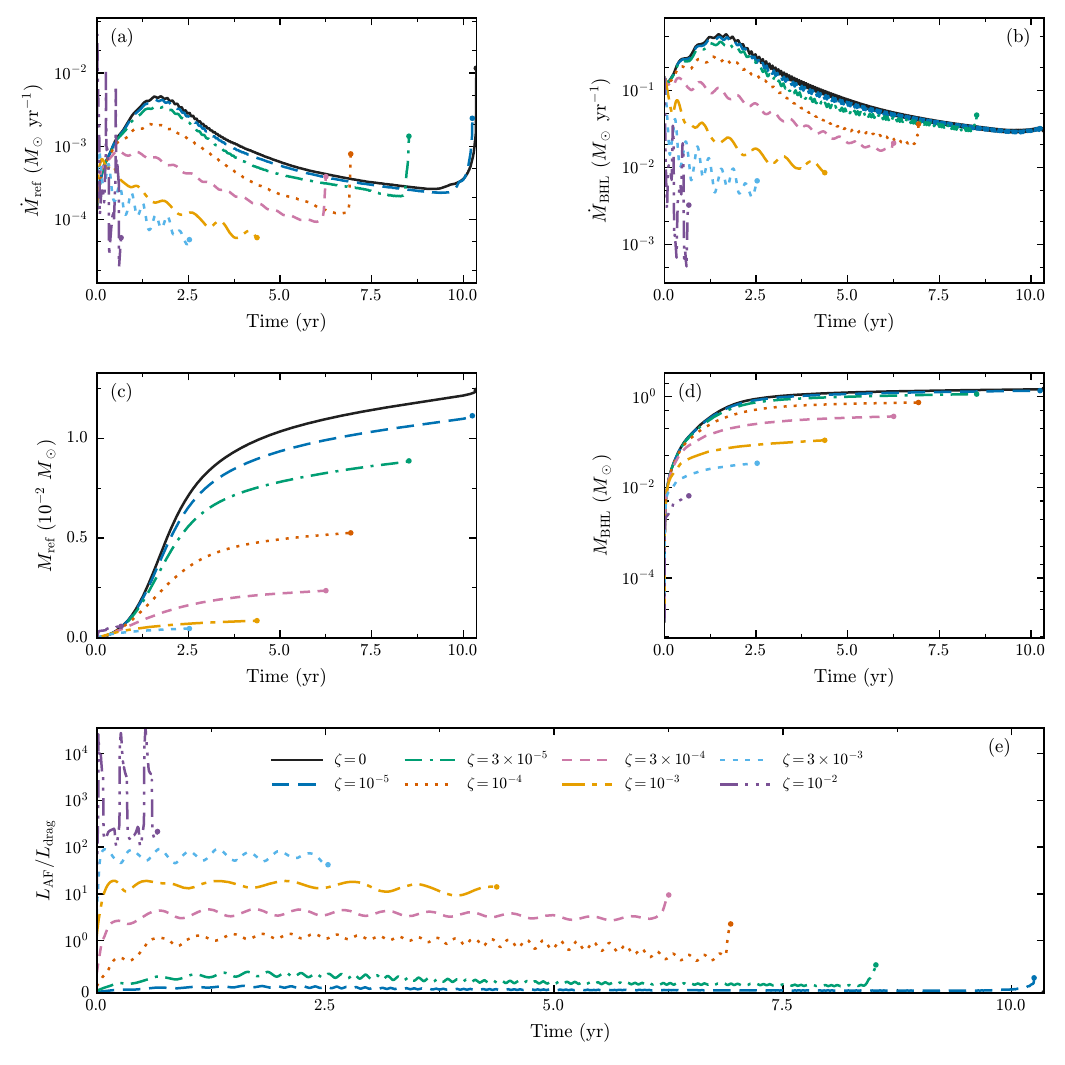}
\caption{Reference and BHL mass-flux histories (top), their time integrals (middle), and the AF-to-drag power ratio (bottom). The reference mass integral is in $10^{-2}\,M_{\odot}$ and the BHL integral in $M_{\odot}$. Zero cumulative masses are omitted on logarithmic axes. The lower signed-logarithmic scale is linear between $-1$ and $1$, retaining the zero-feedback curve.}\label{fig:a1}
\end{figure}

Figure~\ref{fig:a1} compares the mass-flux histories and their time integrals. The largest integrated reference rate is $0.0124\,M_{\odot}$, corresponding to 0.8861\% of the NS mass and 0.1500\% of the initial envelope mass. This supports neglecting NS mass growth in the adopted prescription. In the same no-feedback model, the BHL comparison integral reaches $1.459\,M_{\odot}$, illustrating how strongly the adopted prescription reduces the estimated accretion.

The normalization of $\zeta$ is tied to the adopted accretion prescription. In the models of \citet{Grichener2021}, the coefficient multiplying the unperturbed BHL accretion power incorporates the reduction in accretion rate, the conversion efficiency into jets, and the density response to feedback. In our calculations, the corresponding instantaneous coefficient relative to the BHL rate in the evolved envelope is $\zeta\dot M_{\rm ref}/\dot M_{\rm BHL}$. At 3 yr in the $\zeta=3\times10^{-4}$ model, $\dot M_{\rm ref}=3.27\times10^{-4}$ and $\dot M_{\rm BHL}=5.20\times10^{-2}\,M_{\odot}\,\mathrm{yr}^{-1}$, giving a coefficient of $1.89\times10^{-6}$. At this epoch $\mathcal M=1.91$. With the supersonic BHL rate $4\pi(GM_{\rm NS})^2\rho/u^3$ used by \citet{Grichener2021}, our deposited fraction is $1.31\times10^{-6}$. On the same local normalization their adopted accretion and jet-conversion factors give $0.01$--$0.05$. This conversion changes as the local density stratification, sound speed, and relative velocity evolve. The ratio of the two heating powers provides a direct measure of their competition. On the fitted supersonic branch,
\par
\begin{equation}
\frac{L_{\rm AF}}{L_{\rm drag}}=\zeta\frac{GM_{\rm NS}}{R_{\rm NS} u^2}\frac{\xi C_{a,0.05}}{C_D}.\label{eq:ratio}
\end{equation}

\par

\subsection{Hydrodynamics, Orbital Motion, and Heat Deposition}\label{app:implementation}

The maximum stellar timestep is $10^{-4}$ yr. Additional timestep limits account for dynamical motion, cell contraction, heating, and displacement of the heat source. Each mesh cell is limited to at most $10^{-3}$ of the donor mass, and MESA may remesh the retained stellar material as its structure evolves. Section~\ref{sec:transport} describes the physical transport and outer-boundary conditions; the archived code provides the complete numerical inputs.

The radial stellar force includes the angular average of the softened companion potential,
\begin{equation}
\Phi_2(r,a)=\frac{-2GM_{\rm NS}}{\sqrt{(r+a)^2+\epsilon^2}+\sqrt{(r-a)^2+\epsilon^2}},
\label{eq:phi2}
\end{equation}
with fixed softening $\epsilon=10^{-3}a_0$. In the zero-softening limit this becomes $-GM_{\rm NS}/\max(r,a)$. The relative orbit evolves according to
\begin{equation}
\begin{aligned}
\ddot{\boldsymbol a}&=-\frac{G[M_{\rm enc}(a)+M_{\rm NS}]}{a^3}\boldsymbol a
 +\frac{\boldsymbol F_D}{M_{\rm NS}},\\
\boldsymbol F_D&=-F_D\frac{\boldsymbol u}{u}.
\end{aligned}\label{eq:orbit}
\end{equation}
The relative velocity has components $u_r=v_{{\rm orb},r}-v_r(a)$ and $u_\phi=v_{{\rm orb},\phi}-\Omega(a)a$. An embedded Cash--Karp 5(4) Runge--Kutta scheme advances the orbit and source integrals. The stellar profile is fixed during each stellar step and refreshed between steps. Within a step, $M_{\rm enc}$ is evaluated at the trial orbital radius.

We distribute AF and drag heating through an asymmetric Gaussian centered on the orbit. Following  \citet{Bronner2024}, the inner and outer boundaries satisfy $|r-a|=C_hR_A(r)$, with $C_h=1$, where $R_A(r)=2GM_{\rm NS}/[u(r)^2+c_s(r)^2]$ is the local focusing radius evaluated using the same relative-velocity prescription. We restrict the deposition region to lie between the initial core boundary and the stellar surface, tapering the outermost 10\% of each half to zero. The discrete weights are normalized so that integrating the applied specific heating over mass recovers the step-averaged power $L_{\rm AF}+L_{\rm drag}$.

\subsection{Energy Definitions and Numerical Balance}\label{app:energy}

We calculate the envelope's gravitational, internal, and radial kinetic energies as
\begin{align}
E_{\rm grav}&=-\int_{M_{\rm c,0}}^{M_{\star,0}}\frac{Gm}{r}\,\mathrm{d} m,\\
E_{\rm int}&=\int_{M_{\rm c,0}}^{M_{\star,0}}e_{\rm int}\,\mathrm{d} m,\\
E_{{\rm kin},r}&=\frac12\int_{M_{\rm c,0}}^{M_{\star,0}}v_r^2\,\mathrm{d} m.
\end{align}
All three integrals extend from the fixed initial core boundary, $M_{\rm c,0}$, to the fixed stellar mass, $M_{\star,0}$. The rotational kinetic term follows MESA's moment-of-inertia convention. In the discrete sums, radial and rotational terms use the native face-mass weights $\overline{\Delta m}_k$, whereas internal energy uses cell masses $\Delta m_k$. $E_{\rm grav}$ includes the stellar gravitational energy of the envelope but excludes its interaction with the companion. The H/He ionization reservoir, $E_{\rm rec}$, is included in $E_{\rm int}$. This ionization diagnostic excludes molecular hydrogen dissociation energy. For comparison, we use the circular-orbit estimate $E_{\rm orb}=-GM_{\rm NS} M_{\rm enc}(a)/(2a)$. The orbit itself is advanced using Equation~\ref{eq:orbit}, and drag heating is calculated as $F_Du$.

The escape criteria use
\begin{equation}
\Phi_\star(r)=-G\left[\frac{m(r)}{r}+\int_r^{R_\star}\frac{\mathrm{d} m(r')}{r'}\right],
\qquad \Phi=\Phi_\star+\Phi_2.
\label{eq:fullpotential}
\end{equation}
The integral accounts for the gravitational contribution of shells exterior to the selected radius.

We integrate AF and drag heating, the outer radiative flux, and signed surface-pressure work directly. At 6 yr, the cumulative outward radiative losses are $1.03\times10^{47}$ erg without AF and $1.82\times10^{47}$ erg with intermediate AF. The corresponding signed pressure-work integrals are $+3.2\times10^{44}$ and $+6.8\times10^{44}$ erg.

\begin{figure}[!htbp]
\centering
\includegraphics[width=\textwidth,height=.70\textheight,keepaspectratio]{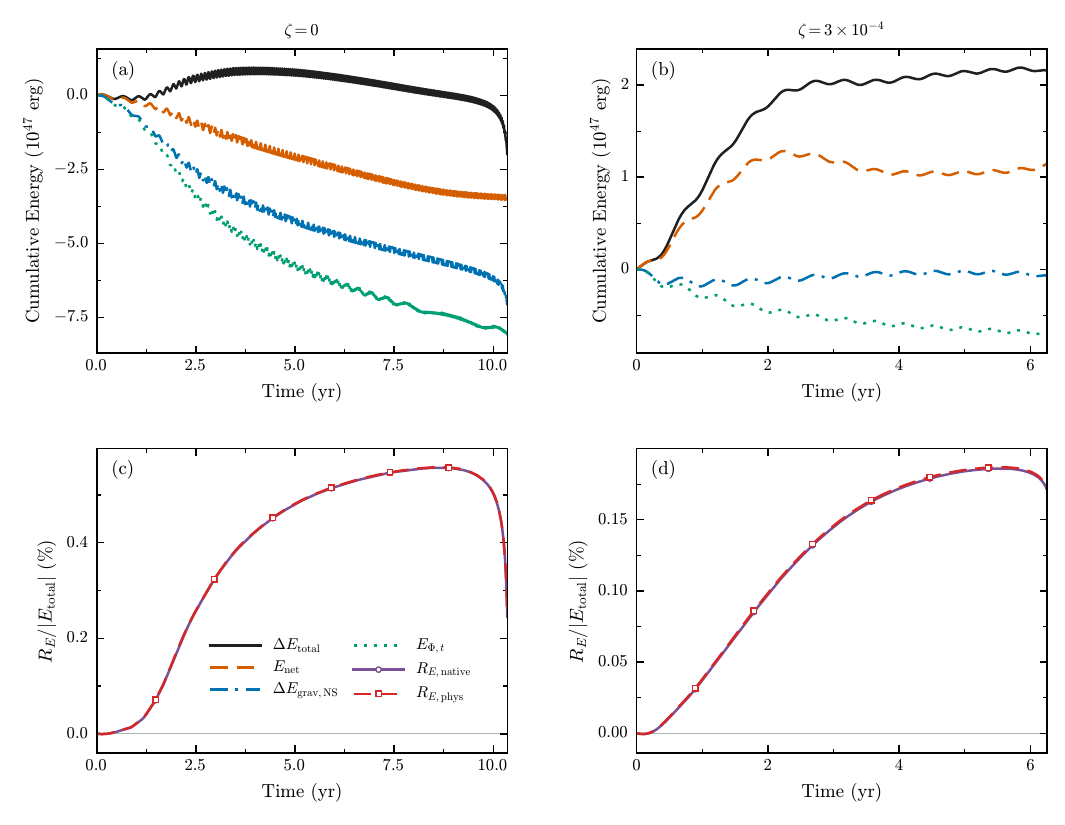}
\caption{Full-star energy balance for $\zeta=0$ (left) and $3\times10^{-4}$ (right). Upper panels compare the total-energy change $\Delta E_{\star+2}$ with the integrated energy inputs and losses $E_{\rm net}$. The separately plotted $\Delta E_{\rm grav,NS}=\Delta U_2$ is already in the total, and $E_{\Phi,t}$ is already in $E_{\rm net}$. Lower panels show the signed residual as a percentage of the absolute instantaneous full-star energy. Purple curves use the native energy convention, while red open squares replace its rotational term with physical rotational kinetic energy. The two lower panels have different ordinate ranges.}\label{fig:a3}
\end{figure}

We check the numerical balance separately for the full stellar model,
\begin{align}
E_{\rm net}(t)&=\Delta E_{\rm sources}+\Delta E_{\dot M}+\Delta E_{\Phi,t},\\
\mathcal R_E(t)&=\Delta E_{\star+2}-E_{\rm net}(t),\label{eq:residual}\\
\epsilon_E(t)&=100\,\frac{\mathcal R_E(t)}{|E_{\star+2}(t)|}\quad(\%).\label{eq:residual_percent}
\end{align}
Here, $\Delta X=X(t)-X(t_0)$, with $t_0$ the first retained CE state. $E_{\star+2}$ is MESA's native stellar total energy with the companion interaction, $U_2=\sum_k\overline{\Delta m}_k\Phi_2(r_k,a)$, included once. The source term comprises AF and drag heating, nuclear input, neutrino losses, outer-boundary radiation, pressure work, and MESA's native inner-boundary, irradiation, and $^{22}$Ne terms. Because all mass remains on the grid, the mass-flow term vanishes. $E_{\Phi,t}$ accounts for the explicit time dependence of the companion potential. Figure~\ref{fig:a3} shows the full-star balance for $\zeta=0$ and $3\times10^{-4}$. The maximum absolute residuals are $3.30\times10^{47}$ and $1.10\times10^{47}$ erg, respectively; normalized as in Equation~\ref{eq:residual_percent}, their maximum magnitudes are 0.56\% and 0.19\%. When the cumulative heat inputs cross at $2.052$ yr, the signed residuals are $+1.060\times10^{47}$ erg without AF and $+5.933\times10^{46}$ erg with intermediate AF. At 6 yr they are $+3.056\times10^{47}$ and $+1.079\times10^{47}$ erg, respectively.

For moving gas, the prescribed drag dissipation $F_Du$ differs from the orbital drag work $-\boldsymbol F_D\cdot\boldsymbol v_{\rm orb}$ by the work associated with the reaction force on the gas. Our prescription deposits drag heat but omits this reaction force from the gas momentum equation. Consequently, the corresponding reaction work and torque are absent from the gas budget, so the combined binary energy and angular momentum are not conserved by the model.

\par

\subsection{Optically Thin Gas and the Outer Boundary}\label{app:boundary}

An optically thin exterior develops in both representative calculations. The mass at $\tau<1$ reaches approximately $0.44\,M_{\odot}$ at 5.01 yr without AF and $2.16\,M_{\odot}$ at 3.23 yr with $\zeta=3\times10^{-4}$. At the latter time, the outer boundary is at $3.72\times10^3\,R_{\odot}$, while the $\tau=1$ surface is at $2.47\times10^3\,R_{\odot}$. As the optical-depth profile evolves, the $\tau=1$ surface moves outward through the extended AF envelope. By the last retained model, at 6.25 yr, only $5.0\times10^{-3}\,M_{\odot}$ remains at $\tau<1$.

In the intermediate-feedback calculation, the cumulative heat deposited at $\tau<1$ is approximately $1.4\times10^{-6}$ of the total AF-plus-drag input. Radiative cooling from the heated envelope still depends on transport through the overlying gas. During CE evolution, MESA applies its flux limiter with \mbox{use\_flux\_limiting\_with\_dPrad\_dm\_form} set to true in the radiation-pressure form of the temperature-gradient equation. We impose the blackbody relation at the outermost retained mass shell, whereas the optical surface evolves within the grid. The reported radiative losses therefore depend on the adopted flux-limited transport and outer-boundary closure, especially when the optically thin exterior is extended.

\begin{figure}[!htbp]
\centering
\includegraphics[width=\textwidth,height=.77\textheight,keepaspectratio]{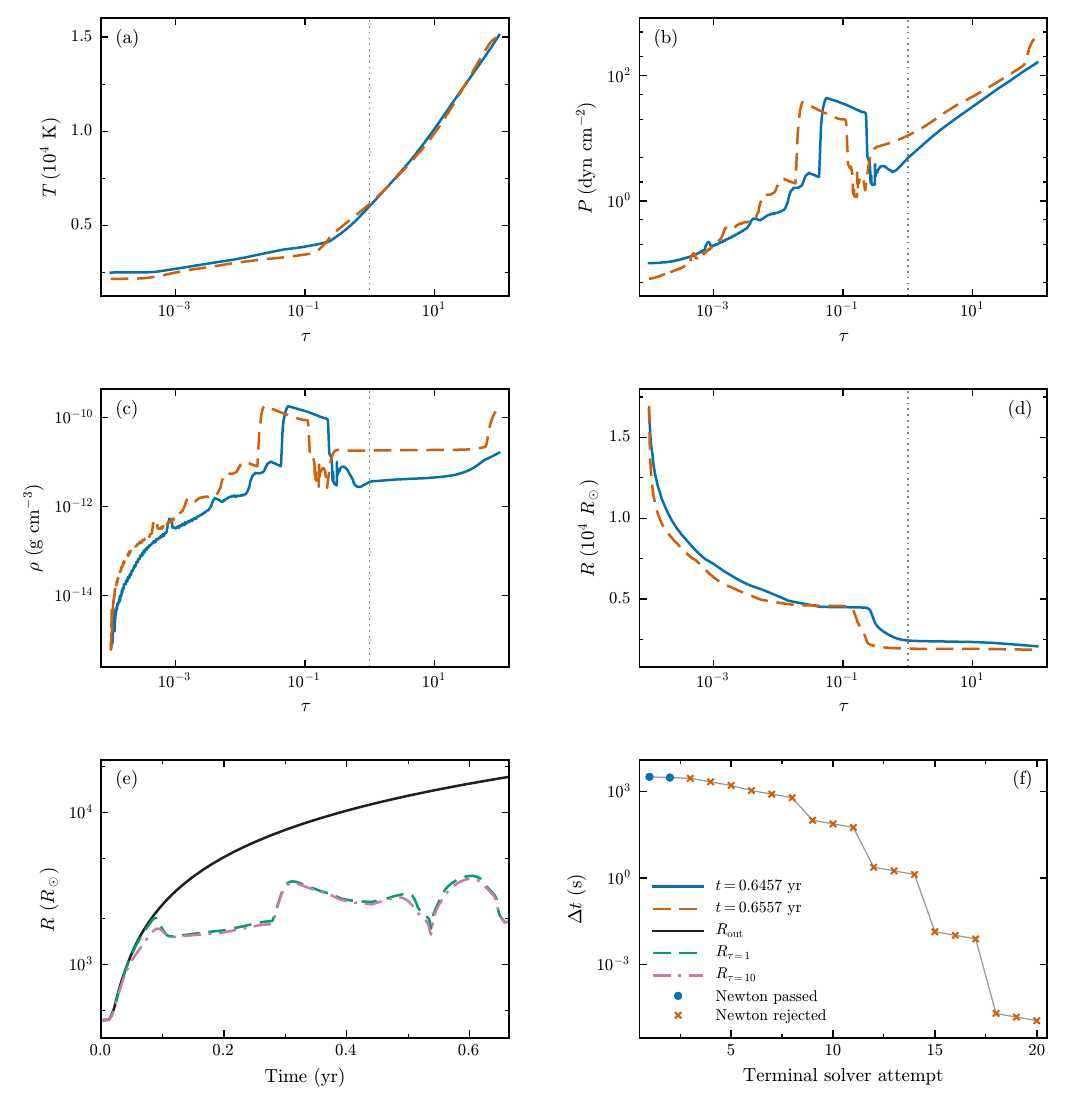}
\caption{Outer layers of the $\zeta=10^{-2}$ model at 0.64575 and 0.65575 yr (saved models 7000 and 7100). The first four panels cover $\tau\leq100$, with dotted lines at $\tau=1$. The lower-left panel compares the outer and optical radii. The lower-right panel shows the Newton convergence and rejection statuses of terminal trial steps.}\label{fig:a4}
\end{figure}

Figure~\ref{fig:a4} shows the outer layers of the strongest-feedback model shortly before termination. From 0.64575 to 0.65575 yr, the outer radius increases from $1.67\times10^4$ to $1.69\times10^4\,R_{\odot}$, whereas the radius of the $\tau=1$ surface decreases from $2.45\times10^3$ to $1.94\times10^3\,R_{\odot}$. Over the same interval, the mass at $\tau<1$ rises from 0.90 to $0.96\,M_{\odot}$.

At the later epoch, the optically thin gas spans temperatures of approximately 2200--6200 K. Its density reaches a local maximum of $1.82\times10^{-10}\,\mathrm{g\,cm^{-3}}$ at $4.62\times10^3\,R_{\odot}$, compared with $6.96\times10^{-16}\,\mathrm{g\,cm^{-3}}$ at the outer grid boundary. The blackbody boundary therefore samples much more dilute gas than the optical surface, with an extended region for radiative transfer between them.

The last retained model is at 0.66425 yr. During the terminal attempts, the timestep falls from order $10^3$ s to order $10^{-5}$ s before reaching the imposed minimum. Figure~\ref{fig:a4} records Newton convergence and the subsequent rejection of trial steps. These diagnostics place the timestep failure in the extended, optically thin phase but do not identify its location within the stellar mesh.
\par

\subsection{Forces During Fallback and Orbital Expansion}\label{app:forces}
We evaluate the radial forces on the returning shell at $m\simeq7.49\,M_{\odot}$ in the intermediate-feedback model. From 6.22 to 6.25 yr, it contracts from 486 to $436\,R_{\odot}$ and its inward speed increases from 35 to $40\,\mathrm{km\,s^{-1}}$. At 6.25 yr, the outer edge of the heated region is at $305\,R_{\odot}$, interior to the shell. Differencing the pressures of neighboring cells and interpolating to the shell gives an outward pressure acceleration of $0.35\,\mathrm{cm\,s^{-2}}$. The inward gravitational acceleration, including the averaged companion force, is $1.28\,\mathrm{cm\,s^{-2}}$. Across four saved profiles, pressure supplies 26--27\% of the acceleration required to balance gravity. Meanwhile, the shell at $10\,M_{\odot}$ and $4.49\times10^3\,R_{\odot}$ continues to move outward at $5.9\,\mathrm{km\,s^{-1}}$.

For orbital expansion, the radial form of Equation~\ref{eq:orbit} is
\begin{equation}
\ddot a=\frac{h^2}{a^3}-\frac{G[M_{\rm enc}(a,t)+M_{\rm NS}]}{a^2}+\frac{F_{D,r}}{M_{\rm NS}},
\end{equation}
where $F_{D,r}=-F_Du_r/u$. In the strongest model, the separation grows from a local minimum of $387.1\,R_{\odot}$ at 0.0476 yr to $429.7\,R_{\odot}$ at 0.604 yr. During this interval $h$ decreases by 0.57\% and the enclosed donor mass falls from 11.19 to $10.18\,M_{\odot}$.

Integrating the radial acceleration terms to the maximum outward speed at 0.346 yr gives velocity changes of $+2.84\,\mathrm{km\,s^{-1}}$ from centrifugal acceleration and gravity combined and $+0.24\,\mathrm{km\,s^{-1}}$ from radial drag. Their sum matches the measured increase of $3.08\,\mathrm{km\,s^{-1}}$. From then until the separation reaches its maximum, the corresponding changes are $-3.20$ and $+0.12\,\mathrm{km\,s^{-1}}$. The changing balance between gravity and centrifugal acceleration therefore drives most of the excursion, while the expanding gas supplies a smaller outward drag impulse. The orbit continues to expand for a time after its net acceleration becomes inward.

\subsection{Initial Structure and Convective Transport}
\label{app:convection}

\begin{figure}[!htbp]
\centering
\includegraphics[width=\textwidth,height=.76\textheight,keepaspectratio]{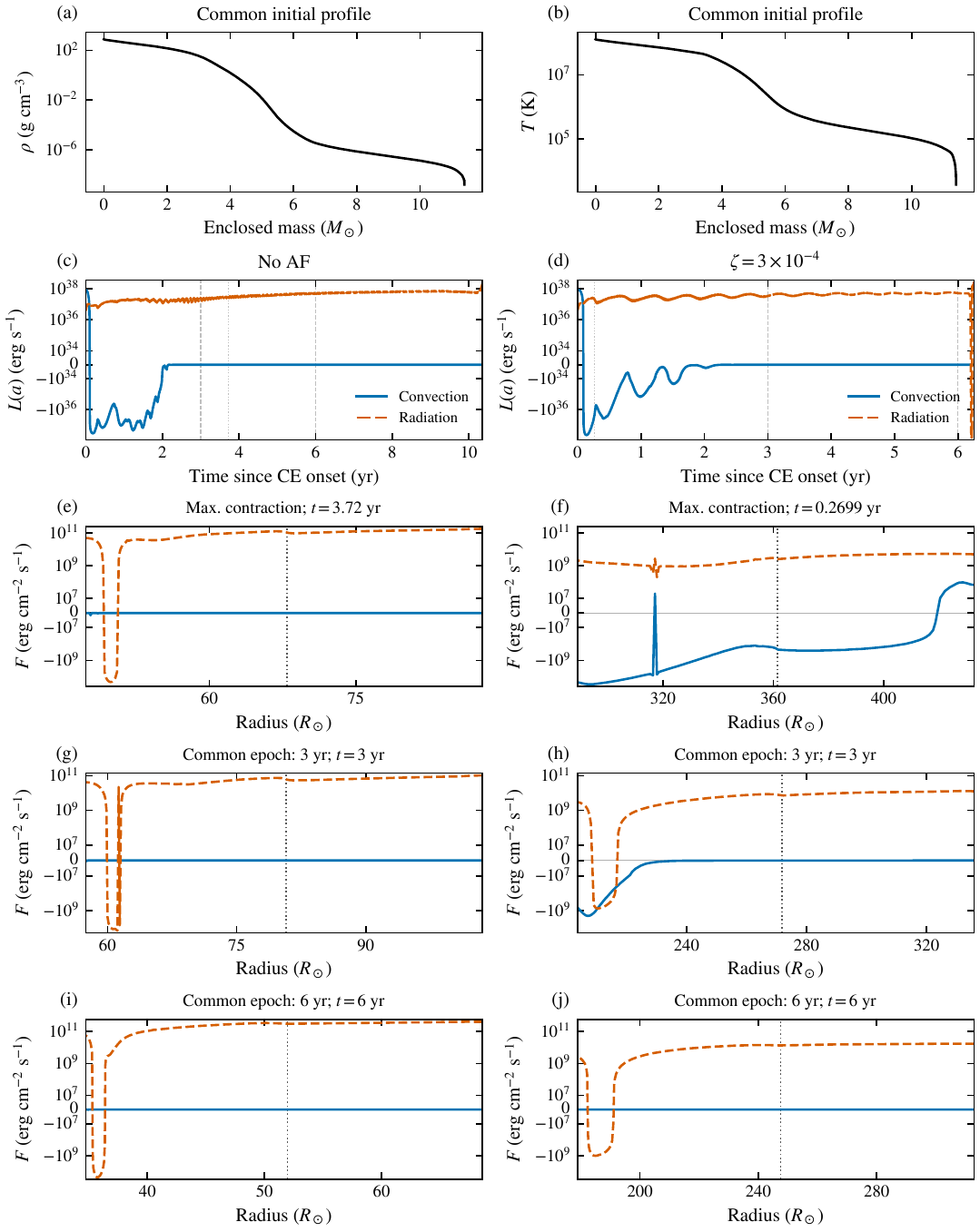}
\caption{Initial structure and energy transport. Panels (a) and (b) show the common initial density and temperature profiles. Panels (c) and (d) show the convective and radiative luminosities at the companion for $\zeta=0$ and $3\times10^{-4}$, respectively. Panels (e)--(j) show radial fluxes across the heated region, with no AF in the left column and intermediate AF in the right column. The rows sample the most rapid fractional orbital contraction and the common ages of 3 and 6 yr; the actual profile times are indicated above each panel. Blue solid and orange dashed curves denote convection and radiation, respectively, with outward transport positive. Vertical dotted lines mark the companion in the flux panels and the selected epochs in the luminosity histories. The symmetric logarithmic scales are linear within $|L|\leq10^{34}\,\mathrm{erg\,s^{-1}}$ and $|F|\leq10^7\,\mathrm{erg\,cm^{-2}\,s^{-1}}$.}
\label{fig:a5}
\end{figure}

Figure~\ref{fig:a5}(a) and (b) show the common initial density and temperature profiles of the eight calculations. Panels (c) and (d) track the convective and radiative luminosities at the companion, while the remaining panels show the corresponding radial fluxes across the heated region. The first pair of flux profiles is taken near the maximum instantaneous fractional orbital contraction, measured by the largest positive value of $-v_{r,\rm orb}/a$. The nearest saved profiles are at 3.72 yr without AF and 0.2699 yr for $\zeta=3\times10^{-4}$. Profiles at 3 and 6 yr provide equal-age comparisons between these two models over their shared evolution.

We take outward flux as positive and calculate the net energy loss from the heated region as the luminosity at its outer boundary minus that at its inner boundary, separately for convection and radiation. In the early AF profile, convection carries energy inward across most of the heated region. The convective luminosities at its inner and outer boundaries are approximately $-1.07\times10^{38}$ and $7.61\times10^{35}\,\mathrm{erg\,s^{-1}}$, respectively. The resulting net convective loss is $1.08\times10^{38}\,\mathrm{erg\,s^{-1}}$, mainly through the inner boundary, compared with a radiative loss of $4.50\times10^{37}\,\mathrm{erg\,s^{-1}}$. Thus, at this stage, convection carries heat from the source into deeper layers, while radiation transports energy toward the exterior.

By 3 yr, the net convective contribution is negligible without AF and about 2\% of the radiative contribution with AF\@. The net radiative powers are $5.99\times10^{37}$ and $8.06\times10^{37}\,\mathrm{erg\,s^{-1}}$, respectively. At 6 yr, the heated regions span approximately $35$--$69\,R_\odot$ without AF and $179$--$313\,R_\odot$ with AF\@. Their net radiative powers are $1.13\times10^{38}$ and $9.87\times10^{37}\,\mathrm{erg\,s^{-1}}$, respectively, and the net convective contributions are negligible. These radiative powers amount to approximately 11\% and 23\% of the instantaneous drag-plus-AF heating within the respective regions. Radiation flows inward in narrow layers near the inner boundaries but outward through most of the heated material. Its local direction therefore varies even though the region loses energy to radiation overall.

Convection remains significant in the expanded envelope beyond the radial ranges shown in the flux panels. At 6 yr, the full profiles reach maximum outward convective luminosities of $6.93\times10^{38}\,\mathrm{erg\,s^{-1}}$ near $2.26\times10^3\,R_\odot$ without AF and $2.47\times10^{38}\,\mathrm{erg\,s^{-1}}$ near $688\,R_\odot$ with AF\@. The transport thus shifts from appreciable inward convection near the early AF heat source to predominantly radiative energy loss from the heated region at the later comparison epochs, while convection continues to carry energy through the outer envelope.

\subsection{Local Flow and Duration of the Calculations}\label{app:local}

\begin{figure}[!htbp]
\centering
\includegraphics[width=\textwidth,height=.77\textheight,keepaspectratio]{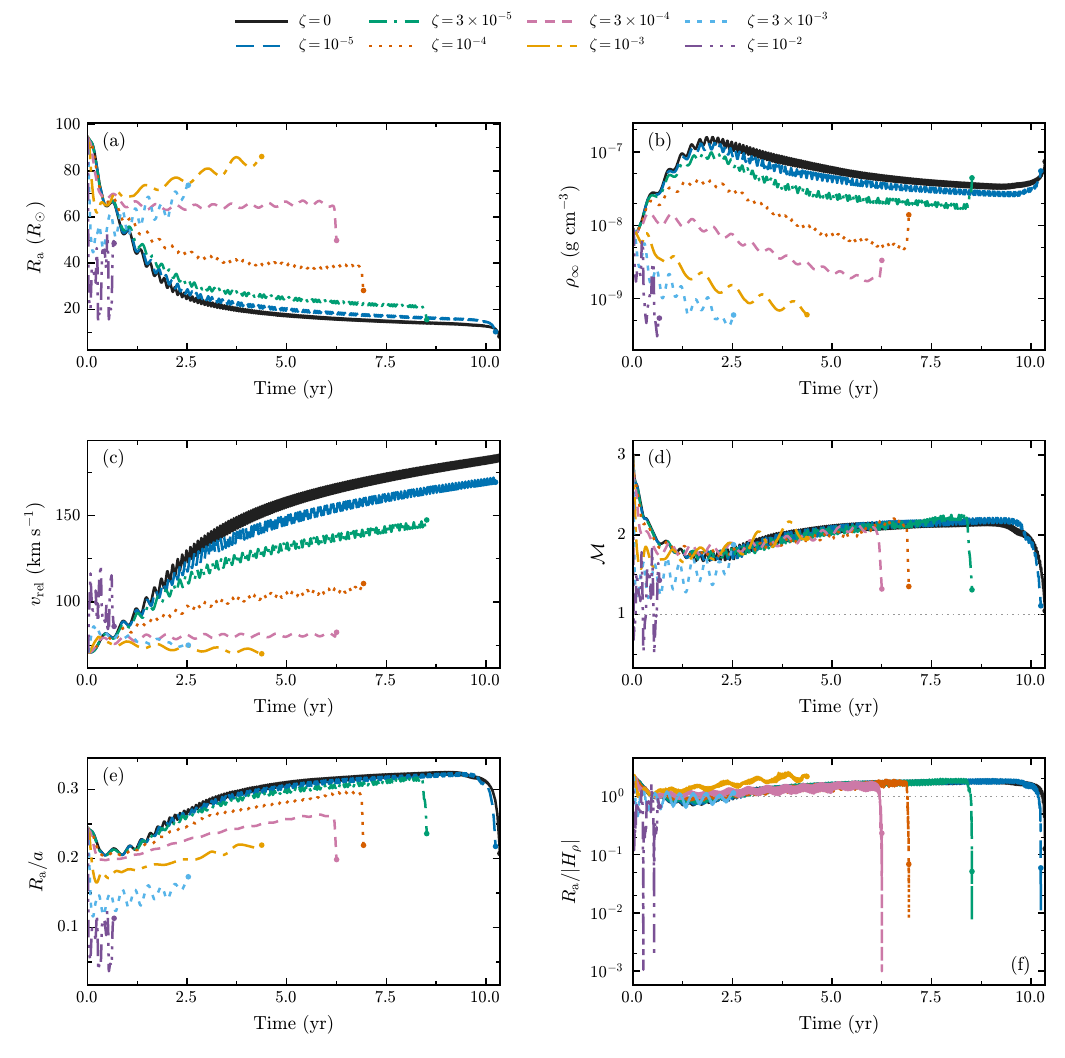}
\caption{BHL focusing radius, density at the companion, relative speed, Mach number, and the focusing radius divided by separation and density scale height. Dotted lines mark Mach unity or equal length scales. The BHL radius differs from the $R_{\rm HL}$ used to normalize the supersonic coefficients.}\label{fig:a2}
\end{figure}

Figure~\ref{fig:a2} tracks the density, relative velocity, Mach number, and focusing scale at the companion. The initial relative speed is about $70\,\mathrm{km\,s^{-1}}$, and $R_{\rm BHL}$ is approximately $95\,R_{\odot}$. For retained states evaluated with the supersonic fit, the local mass ratio, $q_r=M_{\rm NS}/M_{\rm enc}(a)$, spans 0.124--0.246 and the Mach number spans 1.15--3.01. Both lie within the fitting ranges, $0.1\leq q_r\leq1/3$ and $1.15\leq\mathcal M\leq5$. Over these states, $R_{\rm BHL}/a$ ranges from approximately 0.05 to 0.33. The density also varies substantially across the focusing region: $R_{\rm BHL}/|H_\rho|$ reaches about 2.6, where $H_\rho=(\mathrm{d}\ln\rho/\mathrm{d}r)^{-1}$. The stratified-flow coefficients account for finite density gradients.

The local-flow approximation also depends on the envelope's geometry and time evolution. Initially, the companion is about $43\,R_{\odot}$ below the stellar surface, a distance smaller than the nominal focusing radius. Curvature, the nearby free surface, and subsequent radial expansion therefore produce departures from a steady flow past the companion. We evaluate the focusing radius shown in Figure~\ref{fig:a2} without imposing a geometric cap. The five calculations with $\zeta\leq3\times10^{-4}$ terminate when a local density inversion makes the adopted stratified-flow prescription inapplicable, consistent with the restriction discussed by \citet[Section~5.3]{Everson2020}. The three higher-efficiency calculations instead reach the minimum timestep. Table~\ref{tab:coverage} lists the final retained state of each calculation.

In the last saved profiles the density rises outward across part of the heated region ($42$--$49\,R_{\odot}$ without AF and $278$--$305\,R_{\odot}$ with intermediate AF). The gas near the orbit is also moving inward and being compressed, so these profiles do not isolate heating as the cause of the inversion. We evaluate the coefficients of \citet{De2020} from the local mass ratio, Mach number, and adiabatic exponent. Through 6 yr both orbits remain within the fitted ranges of mass ratio and Mach number, and the density gradient at each orbit remains negative. The first step rejected because of an inversion follows the last accepted state at $10.3548$ yr without AF and $6.2525$ yr with AF. Holding the coefficients at their limiting values when the gradient inverts would affect only the subsequent continuation. The separate $\Gamma_1<4/3$ endpoint treatment already applies before 6 yr.

The $\zeta=3\times10^{-4}$, $10^{-3}$, and $3\times10^{-3}$ models receive all recorded AF energy while the supersonic fit applies. In the strongest-feedback model, 80.32\% of the AF energy comes from the subsonic prescription, 5.28\% from the transition, and 14.39\% from the supersonic fit, within rounding. Its strong early response is therefore especially sensitive to the low-Mach accretion prescription.

\par
\begin{table*}[t]
\centering
\caption{Calculation Endpoints, Reference Mass Integrals, and Energy Residuals\label{tab:coverage}}
\small
\setlength{\tabcolsep}{6pt}
\begin{tabular*}{\textwidth}{@{\extracolsep{\fill}}lccccccc@{}}
\toprule
$\zeta$ & Last model & $t_{\rm end}$ & $a_{\rm end}$ & $M_{\rm ref}$ & $\max|\epsilon_E|$ & $\epsilon_E(t_{\rm end})$ & Stop \\
 & & (yr) & ($R_{\odot}$) & ($10^{-3}\,M_{\odot}$) & (\%) & (\%) & \\
\midrule
$0$ & 104047 & 10.3548 & 40.21 & 12.406 & 0.5572 & +0.2451 & D \\
$10^{-5}$ & 102958 & 10.2459 & 47.28 & 11.131 & 0.5135 & +0.2736 & D \\
$3\times10^{-5}$ & 85781 & 8.5168 & 65.73 & 8.867 & 0.4415 & +0.4138 & D \\
$10^{-4}$ & 69795 & 6.9295 & 128.54 & 5.259 & 0.3127 & +0.2917 & D \\
$3\times10^{-4}$ & 63025 & 6.2525 & 251.14 & 2.362 & 0.1859 & +0.1711 & D \\
$10^{-3}$ & 44241 & 4.3720 & 392.86 & 0.856 & 0.1057 & +0.1057 & T \\
$3\times10^{-3}$ & 25998 & 2.5278 & 425.15 & 0.460 & 0.0799 & +0.0799 & T \\
$10^{-2}$ & 7185 & 0.6642 & 428.49 & 0.573 & 0.0164 & +0.0158 & T \\
\bottomrule
\end{tabular*}
\par\smallskip
\noindent\parbox{\textwidth}{\footnotesize\textit{Note.} The endpoint is the last retained CE model. $M_{\rm ref}=\int\dot M_{\rm ref}\,\mathrm{d} t$ is the mass implied by the heating prescription. $\epsilon_E$ is defined in Equation~\ref{eq:residual_percent}. D denotes termination when a density inversion invalidates the local-flow prescription, and T the minimum timestep.}
\end{table*}

\subsection{Rotation and Angular Momentum}
\label{app:angular}

\begin{figure}[!htbp]
\centering
\includegraphics[width=\textwidth,height=.72\textheight,keepaspectratio]{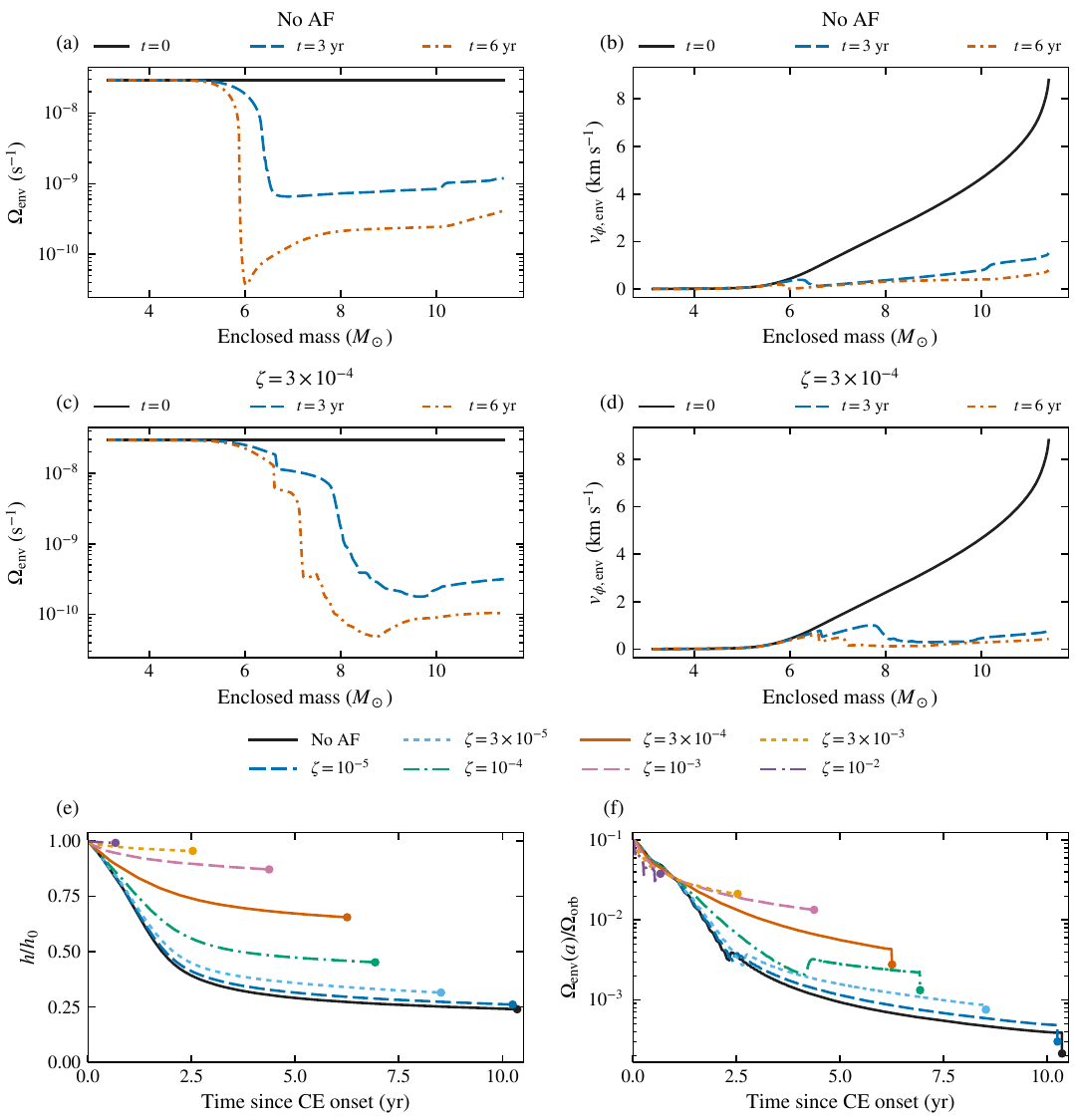}
\caption{Envelope rotation and orbital angular momentum. Panels (a)--(d) show the envelope angular velocity (left) and azimuthal speed, $v_{\phi,\rm env}=\Omega_{\rm env}r$ (right), against enclosed mass for $\zeta=0$ (top) and $3\times10^{-4}$ (middle). Black solid, blue dashed, and orange dash-dotted curves show initialization and the common ages of 3 and 6 yr, respectively; core material is excluded. Panel (e) shows the orbital specific angular momentum, $h=a v_{\phi,\rm orb}$, normalized to its first accepted CE value $h_0$. Panel (f) shows the local gas-to-orbit angular-frequency ratio, with $\Omega_{\rm orb}=v_{\phi,\rm orb}/a$. The bottom panels include all eight models, identified by the common legend, and endpoint markers denote their last accepted states.}
\label{fig:a6}
\end{figure}

Figure~\ref{fig:a6}(a)--(d) compares the envelope's rotation at initialization and at the common ages of 3 and 6 yr. As the envelope expands, its initially uniform rotation becomes differential: the inner layers retain relatively rapid rotation, while the exterior slows substantially. At 6 yr, the surface angular velocities are approximately $4.18\times10^{-10}\,\mathrm{s^{-1}}$ without AF and $1.02\times10^{-10}\,\mathrm{s^{-1}}$ with intermediate AF, compared with the common initial value of $2.94\times10^{-8}\,\mathrm{s^{-1}}$. The outermost layers therefore rotate more slowly in the more extended AF envelope.

Stellar rotation evolves with the changing structure and MESA's internal angular-momentum transport. Tidal synchronization is disabled, and we do not deposit the orbital drag torque in the envelope. Under this treatment, the total stellar spin angular momentum remains near $3.70\times10^{52}\,\mathrm{g\,cm^2\,s^{-1}}$, with a maximum fractional variation below $5\times10^{-12}$ across the eight calculations. The changing rotation profiles thus reflect expansion and internal redistribution.

Panel (e) shows the orbital specific angular momentum, $h=a v_{\phi,\rm orb}$, normalized to its value at the first accepted CE step. Because the central gravitational force exerts no torque, the decrease in $h$ is due to the prescribed drag. At 3 yr, $h/h_0$ is 0.355 without AF and 0.719 with intermediate AF; at 6 yr, it is 0.276 and 0.658, respectively. The weaker orbital-angular-momentum loss with AF accompanies the reduced drag in the expanded envelope. In the higher-efficiency models, orbital angular momentum continues to decline during the temporary outward excursions. \citet{Meyer1979} transferred orbital angular momentum to the envelope and redistributed it by turbulent convection in a 1D model. In the 3D simulation of \citet{Bhattacharyya2026}, gas on scales comparable to the orbital separation exerted most of the gravitational torque on the binary during slow inspiral.

Panel (f) compares the local gas angular velocity with the instantaneous orbital frequency, $\Omega_{\rm orb}=v_{\phi,\rm orb}/a$. At 6 yr, the gas-to-orbit frequency ratios are $7.20\times10^{-4}$ without AF and $4.47\times10^{-3}$ with intermediate AF\@. Both models retain a large azimuthal velocity difference between the companion and the gas. The lower drag with AF is therefore associated primarily with the reduced density along its wider orbit, consistent with Section~\ref{sec:sequence}.

Near the endpoints of the $\zeta=0$, $10^{-5}$, $10^{-4}$, and $3\times10^{-4}$ calculations, changes in the local gas rotation dominate the sharp declines in the plotted curves. During the final 0.05 yr, the gas angular velocity at the companion falls by approximately 37\%--45\%, whereas the orbital frequency changes by less than 3\%. This occurs shortly before a local density inversion terminates each calculation under the adopted flow prescription (Appendix~\ref{app:local}).

\clearpage
\par

\bibliographystyle{aasjournalv7.1}
\bibliography{references}
\end{document}